%% file: main.tex
\pdfoutput=1
\PassOptionsToPackage{hidelinks}{hyperref} 
\PassOptionsToPackage{nocompress}{cite}
\documentclass[letterpaper,twocolumn,10pt]{article}
\usepackage{usenix-2020-09}

\usepackage[nocompress]{cite}
\usepackage[T1]{fontenc}
\usepackage{microtype}
\usepackage{amsmath,amssymb,amsthm}
\usepackage{mathtools}
\usepackage{graphicx}
\usepackage{booktabs}
\usepackage{listings}
\usepackage{refcount} %
\setrefcountdefault{0}
\usepackage{url}
\usepackage{tikz}
\usetikzlibrary{calc,fit,backgrounds,tikzmark}
\usepackage{tabularx}
\usepackage{wrapfig}
\usepackage{color}
\usepackage{threeparttable}
\usepackage{makecell}
\usepackage{multirow,adjustbox,caption}
\newcolumntype{L}{>{\raggedright\arraybackslash}X}
\newcolumntype{C}{>{\centering\arraybackslash}X}
\usepackage{multicol}
\usepackage[shortlabels]{enumitem}
\usepackage{xfrac}
\usepackage{pifont}
\usepackage{subcaption}
\usepackage{xspace}
\usepackage{hyperref}
\usepackage{xurl}
\usepackage[capitalize,noabbrev]{cleveref}
\hypersetup{pdfauthor={}, pdftitle={}, pdfsubject={}}
\input{macros}

\begin{document}

\date{}
\title{\Large \bf \sys: Verifying Data-Race Freedom of Modern GPU Kernels}

\author{
\begin{tabular}{@{}c@{\hspace{4em}}c@{}}
{\rm Ganxiang Yang} & {\rm Yi Rong} \\
Columbia University & Columbia University \\[0.8em]
{\rm Wei Qiang} & {\rm Ronghui Gu} \\
Columbia University & Columbia University and CertiK
\end{tabular}
}

\maketitle
\pagestyle{plain}   

\begin{abstract}
\input{sections/abstact}

\end{abstract}

\input{sections/intro}

\input{sections/background}
\input{sections/overview}

\input{sections/optimization}
\input{sections/eval}
\input{sections/related}
\input{sections/conclusion}

\bibliographystyle{plain}
\bibliography{main}

\clearpage
\appendix
\input{sections/proof}

\end{document}

%% file: macros.tex
\newcommand{\sys}{\textsc{TensorRace}\xspace}
\newcommand{\tilelang}{\textsc{TileLang}\xspace}

\definecolor{mygreen}{HTML}{467E7E}
\definecolor{mygray}{rgb}{0.5,0.5,0.5}
\definecolor{mycodegray}{rgb}{0.2,0.2,0.2}
\definecolor{myblue}{HTML}{144B7D}
\definecolor{myorange}{HTML}{B25A00}
\definecolor{mymauve}{rgb}{0.88, 0.69, 1.0}
\definecolor{applegreen}{rgb}{0.15, 0.55, 0.0}
\definecolor{mred}{rgb}{.80,.12,.30}
\definecolor{grey}{rgb}{0.5,0.5,0.5}
\definecolor{purple2}{rgb}{.75,0,.85}
\definecolor{pistachio}{rgb}{0.58, 0.77, 0.45}
\definecolor{steelblue}{rgb}{.10,.40,.85}
\definecolor{forestgreen}{rgb}{.0,.60,.0}
\definecolor{trz_color}{HTML}{4169e1}

\definecolor{midgray}{gray}{0.4}

\newcommand{\code}[1]{{\textcolor{mycodegray!90}{\texttt{{#1}}}}}

\lstdefinestyle{hbplain}{
  basicstyle=\ttfamily,
  morekeywords={},
  literate={forall}{{$\forall$}}1,
}

\lstdefinestyle{hb}{
  basicstyle=\ttfamily\scriptsize,
  keepspaces=true,
  keywordstyle=\color{kw},
  commentstyle=\itshape\color{mygreen!90},
  stringstyle=\color{str},
  showstringspaces=false,
  numbers=none,
  breaklines=false,
  escapeinside={(*@}{@*)},
  morecomment=[s]{(*}{*)},
  frame=single,
  framerule=0.4pt,
  rulecolor=\color{cmt},
  framesep=4pt,
  basewidth=0.6em,
  morekeywords={HB, Definition, Relation, Axiom, Inductive, Theorem,
                forall, exists, if, then, else, let, in, match, with, end,
                mod, div, when,
                arrive, wait, TMA_LOAD, clear, WGMMA, mbarrier,
                ptx_st_bulk_shared,Kernel,serial,range, AllReduce},
}

\newcommand{\cmark}{$\bullet$}
\newcommand{\xmark}{$\circ$}

\newcommand{\para}[1]{\vspace{3pt}\noindent\textbf{#1.\ }}

\newtheorem{theorem}{Theorem}
\newtheorem{lemma}{Lemma}

\definecolor{dkgreen}{rgb}{0,0.6,0}
\definecolor{ltblue}{rgb}{0,0.4,0.4}
\definecolor{dkviolet}{rgb}{0.3,0,0.5}

\newlength{\ruletextwidth}

\newcommand{\cnt}{\operatorname{cnt}}

\renewcommand{\texttt}[1]{{\small\ttfamily #1}}

\definecolor{qorange}{HTML}{CC7A2A}
\definecolor{dashred}{HTML}{B94A48}
\definecolor{softgreen}{HTML}{DDEED3}
\tikzset{
  wire/.style={draw=qorange, line width=1.2pt},
  gate/.style={draw=qorange, line width=1.2pt, rounded corners=2.5pt,
               minimum width=1.6cm, minimum height=0.9cm, inner sep=0pt},
  ctrl/.style={circle, draw=qorange, fill=qorange, inner sep=1.9pt},
  targ/.style={circle, draw=qorange, line width=1.2pt, inner sep=3.2pt},
  plus/.style={draw=qorange, line width=1.2pt},
  dashedbox/.style={draw=dashred, dashed, line width=1.2pt, rounded corners=4pt},
  highlight/.style={fill=softgreen, draw=none, rounded corners=3pt}
}

\lstdefinestyle{coq}{
  language=Caml,
  frame=single,
  rulecolor=\color{cmt},
  keepspaces=true,
  basewidth=0.54em,
 literate={~}{$\neg$}{1} {<}{{$<$}}{1} {>}{{$>$}}{1} {<po}{{$\prec_{\mathsf{po}}$}}{2} {<=}{{$\le$}}{1} {>=}{{$\ge$}}{1} {->}{{->}}{2} {=>}{{=>}}{2} {notin}{{$\notin$}}{1} {delta_b}{{$\delta_b$}}{2} {cnt_a}{{$\cnt_a$}}{4} {cnt_w}{{$\cnt_w$}}{4} {cnt_tma}{{$\cnt_{tma}$}}{5},
basicstyle=\linespread{1}\ttfamily\scriptsize\color{mycodegray},
  breakatwhitespace=false,       
  breaklines=true,                
  commentstyle=\itshape\color{mygreen!90},
  keywordstyle=\color{mred!90},
  stringstyle=\color{myorange!90},     %
  deletekeywords={rank},            
  keepspaces=true,   
  otherkeywords={uint, Goal, Template, Transition, Function, Inductive, Definition, Relation, Config, Invariant, Fixpoint, Parameter, Record, Axiom, Int, Abstraction,  assert, check-sat, ReplacementRule},
  deletekeywords={get, set,pi},
  morecomment=[s]{(*}{*)},
  emph = {HB, add_spec,  option, fst, snd, Some, None, let, when,  return, IF, USE, FOR, PRECONDITION, ptr_to_int, int_to_ptr, in,nil,exists,forall,and,match,with,then,if,end,else,elif,pname,pbody,fname,rettype,fargs,fbody,false},
  emphstyle=\color{kw},%
  tabsize=2,	                   %
  escapeinside={(*@}{@*)},
}

\NewDocumentCommand{\QcWithBox}{O{blue!80} O{.18} m m m m +m}{%
  \vcenter{\hbox{%
    \begin{tikzpicture}[baseline={(current bounding box.center)}]
      \node (c) at (0,0) {\ensuremath{#7}};%
      \path[use as bounding box] (c.south west) rectangle (c.north east);
      \begin{scope}[on background layer]
        \filldraw[fill=#1, draw=#1, 
        fill opacity=#2, 
        draw opacity=0, 
        line width=.6pt, rounded corners=0pt]
  ([xshift=#3,yshift=#4]c.south west) rectangle
  ([xshift=#5,yshift=#6]c.south west);

      \end{scope}
    \end{tikzpicture}%
  }}%
}

\usepackage[varqu,varl]{inconsolata}   %
\usepackage{upquote}                     %

\makeatletter
\let\old@lstKV@SwitchCases\lstKV@SwitchCases
\def\lstKV@SwitchCases#1#2#3{}
\makeatother
\usepackage{lstlinebgrd}
\makeatletter
\let\lstKV@SwitchCases\old@lstKV@SwitchCases
\lst@Key{numbers}{none}{%
  \def\lst@PlaceNumber{\lst@linebgrd}%
  \lstKV@SwitchCases{#1}{%
    none:\def\lst@PlaceNumber{\lst@linebgrd}\\%
    left:\def\lst@PlaceNumber{\llap{\normalfont
      \lst@numberstyle{\thelstnumber}\kern\lst@numbersep}\lst@linebgrd}\\%
    right:\def\lst@PlaceNumber{\rlap{\normalfont
      \kern\linewidth\kern\lst@numbersep
      \lst@numberstyle{\thelstnumber}}\lst@linebgrd}%
  }{\PackageError{Listings}{Numbers #1 unknown}\@ehc}}
\makeatother

\definecolor{kw}{HTML}{0033B3}
\definecolor{cmt}{HTML}{8C8C8C}
\definecolor{str}{HTML}{067D17}
\definecolor{posbg}{HTML}{FFDCDC}     %
\definecolor{causebg}{HTML}{FFF1C2}   %
\newcommand{\poshl}[1]{{\setlength{\fboxsep}{1.5pt}\colorbox{posbg}{#1}}}
\newcommand{\causehl}[1]{{\setlength{\fboxsep}{1.5pt}\colorbox{causebg}{#1}}}
\lstdefinestyle{tilelang}{
  language=C++,
  frame=single,
  basicstyle=\ttfamily\scriptsize,
  keepspaces=true,
  keywordstyle=\color{kw},
  commentstyle=\color{cmt}\itshape,
  stringstyle=\color{str},
  showstringspaces=false,
  numbers=left, numberstyle=\tiny\color{cmt}, numbersep=6pt,
  xleftmargin=14pt, breaklines=false,
  escapeinside={(*@}{@*)},
  morekeywords={mbarrier, half, bf16, TMA_LOAD, WGMMA, clear, __global__, wait, arrive, __shared__,ptx_st_bulk_shared,Kernel,serial,range, AllReduce, mbarrier_init, expect_tx},
}

\pgfdeclarelayer{pre}
\pgfdeclarelayer{post}
\pgfsetlayers{post, pre,background,main}

\definecolor{bured}{rgb}{0.8, 0.0, 0.0}
\definecolor{dodgerblue}{rgb}{0.12, 0.56, 1.0}
\definecolor{DeepOrange}{HTML}{FF9933}
\definecolor{qblue}{HTML}{C0D4F4}
\definecolor{qgreen}{HTML}{3DC65A}
\definecolor{qpurple}{HTML}{9933FF}

\NewDocumentCommand{\rewdouble}{O{3.2em} O{0.35em} O{1.8ex} O{1.6pt} m m}{%
  \mathrel{\tikz[baseline=-0.6ex]{
    \def\L{#1}\def\G{#2}\def\H{#3}\def\W{#4}
    \pgfmathsetlengthmacro{\hh}{0.80*\H}
    \draw[line width=\W, #5] (0,  0.20ex) -- ({\L-\G-\H},  0.20ex);
    \draw[line width=\W, #5] (0, -0.20ex) -- ({\L-\G-\H}, -0.20ex);
    \fill[#5] ({\L-\G},0) -- ++({-\H}, \hh) -- ++(0,-2*\hh) -- cycle;
    \node[above=0.70ex, text=#5] at ({(\L-\G-\H)/2},0) {\large$\mathsf{#6}$};
  }}%
}

\newlength{\smdispskip}
\newenvironment{smalleq}%
  {\setlength{\smdispskip}{\baselineskip}\small\setlength{\baselineskip}{\smdispskip}}%
  {}

%% file: sections/abstact.tex
GPU kernels are the computational core of modern AI, yet a single data race can silently violate the integrity of training and inference. Formal verification promises data-race freedom, but no existing automated verifier handles asynchronous operations across general kernel inputs. We present \sys, the first automated framework to verify data-race freedom of modern GPU kernels. \sys builds a happens-before graph of the kernel to capture both synchronous and asynchronous operations as nodes and their orderings as edges. To build the graph soundly and efficiently, \sys proposes five well-formedness conditions for kernels. When a kernel satisfies them, \sys can soundly order asynchronous operations by comparing their static \emph{occurrence counts}, without directly reasoning about runtime barrier phases and thread interleavings. \sys then proves a kernel race-free by checking with SMT solvers that the happens-before graph orders every pair of conflicting memory operations. We also introduce a series of optimizations for SMT solving precision and efficiency. We mechanize soundness proofs in Rocq and evaluate \sys on 345 real-world GPU kernels from four libraries, including components of frontier models such as DeepSeek V4 and Kimi Linear, and common machine learning operators. \sys verifies each GPU kernel for NVIDIA Hopper and Blackwell architectures. In verification, we find 12 new harmful races, all confirmed by developers and fixed.

%% file: sections/intro.tex
\section{Introduction}
GPU kernels serve as the computational core of modern AI. 
These programs implement a model's tensor operators, such as matrix multiplication~\cite{Thakkar_CUTLASS_2023} and attention~\cite{vaswani2017attention, dao2022flashattention}, and perform nearly all the computation for training and inference. 
A data race in GPU kernels occurs when two unsynchronized memory operations access the same address and at least one is a write. 
It can silently corrupt output tensors and put months of training at risk~\cite{ma2025understanding, grattafiori2024llama3herdmodels}.

Formal verification can prove data-race freedom over all kernel inputs and thread interleavings, but modern GPU kernels are hard to verify.
The complexity stems from the \emph{asynchronous operations} introduced by modern GPU architectures~\cite{nvidia_h100, nvidia_blackwell}: a kernel can issue an asynchronous data copy that executes as if by another thread, and threads
can observe its completion via barriers~\cite{cuda-guide, Thakkar_CUTLASS_2023}. 
Verification thus requires reasoning about the runtime \emph{barrier phases} at each asynchronous operation~\cite{nvidia_h100}.
However, existing automated verifiers either support synchronous barriers only~\cite{GPUVerify, esbmcgpu, faialaa, volta, m2k} or compute concrete phases on fixed inputs~\cite{weft, sentryward}, leaving modern kernel verification beyond reach.

We introduce \sys, the first automated framework to verify data-race freedom for unmodified, modern GPU kernels.
First, to capture the behaviors of both synchronous and asynchronous operations, \sys constructs a \emph{happens-before graph} for each kernel. 
Each graph node is one execution of a memory or barrier operation, and a directed edge indicates that one node always happens-before the other~\cite{lamportHB}. 
A data race thus occurs between two memory nodes if they access the same address, at least one is a write, and no path orders them with happens-before edges in either direction.
For every pair of memory nodes, \sys checks for a race between them with an SMT solver~\cite{z3, cvc5}.
If all pairs are race-free, the kernel is race-free.

The major challenge of verifying data-race freedom is to \emph{soundly} derive the happens-before edges: an edge asserts that one node happens-before another in all interleavings.
For two same-thread nodes, \sys simply derives edges from the thread's program order. For two cross-thread nodes, the ordering depends on the barrier phase at each node. 
A phase is a runtime value that varies with the thread interleaving. Directly deciding an edge for cross-thread nodes requires enumerating interleavings, causing \emph{state-explosion}~\cite{valmari1996state, clarke2011model}. 
To solve it, we propose five \emph{well-formedness conditions} for GPU kernels. When a kernel satisfies all five, every node carries a static \emph{occurrence count}, which \sys uses as a sound estimate for a barrier's phase at that node. \sys thus derives each cross-thread edge by comparing the two nodes' static occurrence counts, without enumerating interleavings. 
We prove all edge derivations sound in Rocq~\cite{the_rocq_development_team_2025_17473943}.

To scale this sound reasoning to production GPU kernels, \sys employs a suite of optimizations.
First, it automatically infers each occurrence count as a closed form over the loop variables, thereby verifying kernels built on complicated program patterns such as software pipelining~\cite{compiler, aiken1988optimal, lam1988software} and warp specializations~\cite{bauer2011cudadma,bauer2014singe,flashattention3} without unrolling large or unbounded loops.
Second, proving a pair race-free normally requires searching a happens-before path across the whole graph. \sys avoids this expensive search for most pairs with an \emph{alias analysis}: two nodes that access disjoint addresses cannot race, so \sys proves them race-free without the search, reducing verification time by orders of magnitude.
Third, in real-world kernels, data-race freedom can also depend on functional properties over inputs that cannot be inferred from the kernel body alone. \sys allows declaring these \emph{functional constraints} to rule out spurious races, and checks their validity at runtime.

\begin{figure}[t]
\lstset{linebackgroundcolor={%
    \ifnum\value{lstnumber}=\getrefnumber{line:666:unuse} \color{causebg}\fi
    \ifnum\value{lstnumber}=\getrefnumber{line:666:tma-b} \color{posbg}\fi
    \ifnum\value{lstnumber}=\getrefnumber{line:666:clear} \color{posbg}\fi
    }
}
\begin{lstlisting}[style=tilelang]
__global__ void matmul(half *A, half *B, half *C) {
  __shared__ half A_smem[2][bM][bK];  // double-buffer(*@\label{line:666:asmem}@*)
  __shared__ half B_smem[2][bK][bN];  // double-buffer(*@\label{line:666:bsmem}@*)
  mbarrier_init(bar_data[0..1], 1);(*@\label{line:666:init-data}@*)
  mbarrier_init(bar_free[0..1], 128);(*@\label{line:666:init-free}@*)
  mbarrier_init(bar_unuse, 128);(*@\label{line:666:init-unuse}@*)
  if (threadIdx.x >= 128) {(*@\label{line:666:if-tidx}@*)
    if (is_elected(threadIdx.x)) {    // producer(*@\label{line:666:if-elect}@*)
      for (int kp = 0; kp < K/bK; ++kp) {(*@\label{line:666:kp-loop}@*)
        bar_free[kp%2].wait(1-(kp/2)%2);(*@\label{line:666:free-wait}@*)
        bar_data[kp%2].expect_tx((bM*bK+bK*bN)*2);(*@\label{line:666:expect-tx}@*)
        TMA_LOAD(A_smem[kp%2], A, ... bar_data[kp%2]);(*@\label{line:666:tma-a}@*)
        TMA_LOAD(B_smem[kp%2], B, ... bar_data[kp%2]);(*@\label{line:666:tma-b}@*)
        bar_data[kp%2].arrive();(*@\label{line:666:data-arrive}@*)
    }}
  } else {                            // consumer
    clear(B_smem[0]); // TMA_LOAD in flight, race!(*@\label{line:666:clear}@*)
    bar_unuse.arrive();  bar_unuse.wait(0);(*@\label{line:666:unuse}@*)
    for (int kc = 0; kc < K/bK; ++kc) {(*@\label{line:666:kc-loop}@*)
      bar_data[kc%2].wait((kc/2)%2);(*@\label{line:666:data-wait}@*)
      WGMMA(A_smem[kc%2], B_smem[kc%2], acc);(*@\label{line:666:WGMMA}@*)
      bar_free[kc%2].arrive();(*@\label{line:666:free-arrive}@*)
}}}
\end{lstlisting}
\vspace{-6pt}
\caption{A (simplified) miscompiled kernel from \tilelang issue \#666~\cite{tilelang666} on NVIDIA H100. The \poshl{red} line marks the racing operations. The \causehl{yellow} line marks the root cause.}
\label{fig:buggy_666}
\vspace{-6pt}
\end{figure}

We evaluate \sys on 345 real-world GPU kernels from four open-source libraries: \tilelang~\cite{wang2026tilelang}, TileKernels~\cite{deepseekTileKernels}, TileOPs~\cite{tileops}, and FlashQLA~\cite{flashqla2026}.
Among them, the 126 model-specific kernels implement core components of frontier models, such as Manifold Hyper-Connections~\cite{xie2025mhc} in DeepSeek~V4~\cite{deepseekai2026deepseekv4} and Gated DeltaNet~\cite{yang2025gated} in Kimi Linear~\cite{team2510kimi}.
The remaining 219 general-purpose kernels are common operators that every model builds on, such as Matrix Multiplication and FlashAttention~\cite{dao2022flashattention}.
\sys checks that all 345 kernels satisfy all five well-formedness conditions and verifies each as is on NVIDIA Hopper~\cite{nvidia_h100} and Blackwell~\cite{nvidia_blackwell} GPUs.
In verification, \sys finds 12 previously unknown harmful races, nine compiler-introduced and three developer-written, all confirmed and fixed.

%% file: sections/overview.tex
\vspace{-5pt}
\section{Overview}
\vspace{-2pt}
\label{section: overview}

\begin{figure}[t]
  \centering
  \includegraphics[width=\linewidth]{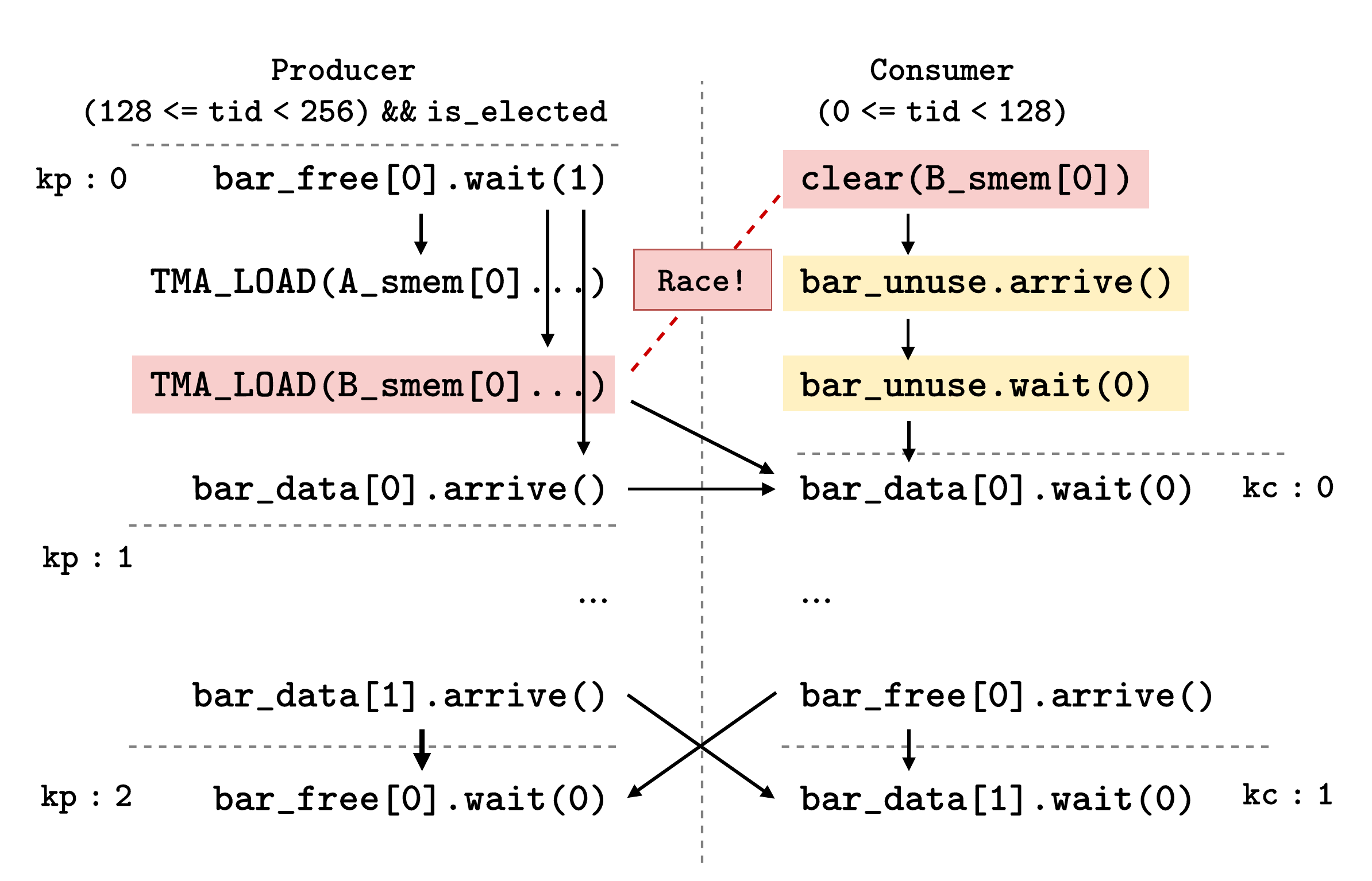}
\vspace{-6pt}
  \caption{The happens-before relation of Figure~\ref{fig:buggy_666}'s kernel.
  Nodes are the producer/consumer operations' executions. 
  The black arrows mark the happens-before orderings. The \poshl{red} dashed line marks the write--write data race.}
\vspace{-6pt}
  \label{fig:buggy_hb}
\end{figure}

\begin{figure*}[t]
  \centering
  \includegraphics[width=1\textwidth]{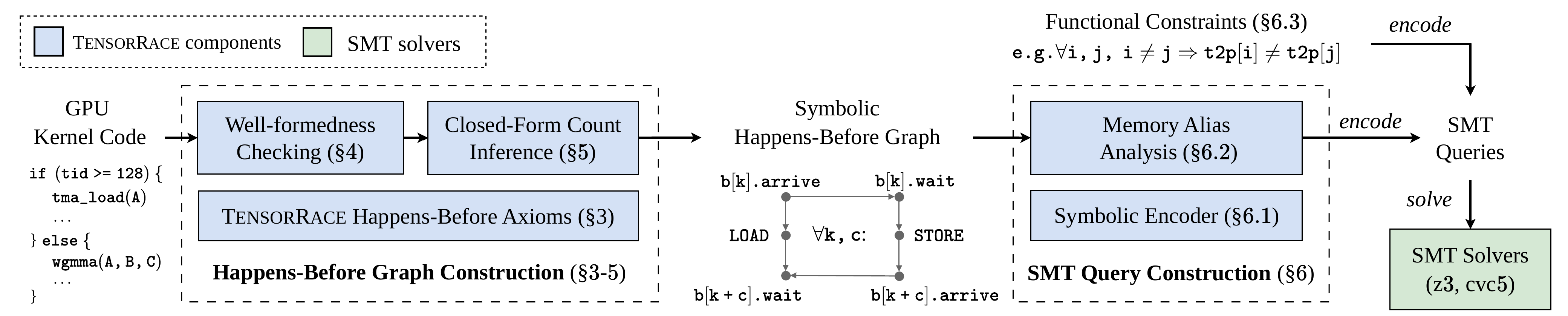}
  \vspace{-10pt}
  \caption{\sys Overview.}
  \label{fig:overview}
  \vspace{-10pt}
\end{figure*}

\noindent We illustrate the \sys workflow with a real data race~\cite{tilelang666} shown in Figure~\ref{fig:buggy_666}: the \tilelang GPU kernel compiler~\cite{wang2026tilelang} miscompiled a General Matrix Multiplication~(GEMM) kernel, introducing a data race that can silently corrupt results when running on an NVIDIA H100 GPU.

\para{A Race from Miscompilation} Figure~\ref{fig:buggy_666} shows the miscompiled GPU kernel that multiplies two input matrices~\code{A} and~\code{B}. For performance, the \tilelang compiler splits the kernel's warpgroups into two roles.
The if-branch~(\text{producer}) elects one thread to asynchronously copy tiles of \code{A/B} from \text{global} to \text{shared memory}~(\code{A\_smem/B\_smem}) via \code{TMA\_LOAD}s~(lines~\ref{line:666:tma-a}--\ref{line:666:tma-b}) using the NVIDIA Tensor Memory Accelerator~(TMA)~\cite{nvidia_h100}.
The else-branch~(\text{consumer}) reads the loaded \code{A\_smem/B\_smem} and multiplies them via a \code{WGMMA} instruction~(line~\ref{line:666:WGMMA}) using the Tensor Core~\cite{nvidia_a100}.
Here \code{A\_smem} and \code{B\_smem} are each \emph{double-buffered} as two pipeline slots (lines~\ref{line:666:asmem}--\ref{line:666:bsmem}): the producer loads the next tile into one slot while the consumer reads the current tile from the other.
To synchronize, the producer and consumer communicate by the \code{arrive} and \code{wait} primitives of Hopper \emph{mbarriers}~\cite{nvidia_h100}, one mbarrier per slot.
Each mbarrier is initialized with an \emph{expected arrival count}~(lines~\ref{line:666:init-data}--\ref{line:666:init-unuse}): its \code{wait} unblocks only after that many \code{arrive}s.
So a \code{wait} on \code{bar\_data}~(line~\ref{line:666:data-wait}) blocks the consumer until the producer issues \code{arrive}~(line~\ref{line:666:data-arrive}) and the \code{TMA\_LOAD}s have delivered as many bytes as \code{expect\_tx} declares~(line~\ref{line:666:expect-tx}).
Symmetrically, a \code{wait} on \code{bar\_free}~(line~\ref{line:666:free-wait}) blocks the producer until all 128 consumers \code{arrive}~(line~\ref{line:666:free-arrive}), marking the slot reusable.

Figure~\ref{fig:buggy_hb} explains the data race with the kernel's \emph{happens-before relation}~\cite{lamportHB}, the order in which operations take effect.
The producer's \code{TMA\_LOAD}~(\code{kp=0}, line~\ref{line:666:tma-b}) and the consumer's \code{clear}~(line~\ref{line:666:clear}) both write \code{B\_smem[0]} and are unordered, causing a write--write race.
They are unordered because the mbarrier and program order only guarantee that \code{TMA\_LOAD} and \code{clear} happens-before \code{bar\_data[0].wait}~(\code{kc=0},~line~\ref{line:666:data-wait}), yet no edge connects the two writes (\code{TMA\_LOAD} and \code{clear}).
This race can silently corrupt the computation result: if the \code{TMA\_LOAD} completes loading bytes first, the \code{clear} then overwrites the freshly loaded \code{B} tile with zeros.
The root cause is a compilation bug: the \tilelang compiler tries to insert a \code{bar\_unuse} barrier (line~\ref{line:666:unuse}) to synchronize.
But \code{bar\_unuse} is only placed inside the consumer, failing to order the producer's \code{TMA\_LOAD}.

We now show how \sys verifies the kernel and detects races. Figure~\ref{fig:overview} shows the workflow: 
\sys takes the kernel code as input, 
constructs a happens-before graph, encodes data-race freedom as a set of SMT queries, and solves each with multiple SMT solvers in parallel.

\para{Happens-Before Relation}\sys constructs a kernel's happens-before~(\code{HB}) relation as a directed graph~(Figure~\ref{fig:buggy_hb}).
The edges are derived by a set of \emph{happens-before axioms}~(\S\ref{section:semantics}), each  encoding one GPU hardware ordering guarantee, such as program order within a single  thread or a matching \code{arrive}/\code{wait} 
pair on an mbarrier. 
We prove all axioms sound under five well-formedness conditions; \sys checks each
statically and rejects any kernel that violates one~(\S\ref{section: conditions}).

For the Figure~\ref{fig:buggy_666} example, one axiom matches \code{arrive}/\code{wait} pairs on \code{bar\_data[]}, and derives one edge per loop iteration. 
Since the producer's \code{kp} and the consumer's \code{kc} each range over \code{[0,K/bK)} (lines~\ref{line:666:kp-loop},~\ref{line:666:kc-loop}), this yields \code{K/bK} edges in total as below.
Writing \code{op@k} for operation \code{op} at iteration \code{k}:
\begin{lstlisting}[style=hb,xleftmargin=1em,xrightmargin=1em]
(* Concrete HB edges on bar_data[] *)
HB(bar_data[0].arrive @ kp=0, bar_data[0].wait @ kc=0)
HB(bar_data[1].arrive @ kp=1, bar_data[1].wait @ kc=1)
HB(bar_data[0].arrive @ kp=2, bar_data[0].wait @ kc=2)
HB(bar_data[1].arrive @ kp=3, bar_data[1].wait @ kc=3)
...
HB(bar_data[(K/bK-1) % 2].arrive @ kp=K/bK-1,
   bar_data[(K/bK-1) % 2].wait @ kc=K/bK-1)
\end{lstlisting}
Figure~\ref{fig:buggy_hb} shows these edges for the first few iterations~(\code{kp<3, kc<2}).
The edges above are the \emph{direct} happens-before edges produced by \sys's axioms; the full happens-before relation is their \emph{transitive closure}:  one node happens-before another whenever a directed path connects them in the graph.

\para{Closed-Form Occurrence Count}
\sys derives happens-before edges by each node's \emph{occurrence counts}: a node's count~$k$ marks it as its thread's $k$-th node of its kind, e.g., the $k$-th \code{bar\_data[0].wait}.
These counts are used to estimate runtime barrier phases, but inferring them poses two challenges.
First, they may depend on runtime interleavings.
Second, directly computing them by loop unrolling does not scale to large or non-constant loop bounds. 
\sys addresses them by automatically inferring each occurrence count as a closed-form expression of loop variables~(\S\ref{section: loop inv}).
We prove the soundness of this static inference for any well-formed kernel; \sys then verifies the correctness of each inferred closed form by induction.
For the Figure~\ref{fig:buggy_666} example, \code{cnt}$_a$\code{(b,k)} counts how many times the producer thread has arrived at  \code{bar\_data[b]} by iteration \code{k}.
The consumer's waits are symmetric, so \code{cnt}$_w$ reuses the same closed form:
\begin{lstlisting}[style=coq,xleftmargin=1em,xrightmargin=1em]
(* Inferred closed-form occurrence count *)
Definition cnt_a (b : nat, k : nat) : nat :=
  if (0 <= b < 2) then (k+2-b)/2  else 0.
(* TensorRace infers cnt_w same as cnt_a by symmetry *)
Definition cnt_w := cnt_a.
\end{lstlisting}

\para{Symbolic Happens-Before Graph}
The previous \code{HB} list enumerates one edge per iteration. With closed-form counts, \sys collapses them into a \emph{symbolic happens-before graph} whose edges are universally quantified over the loop variables, so a single SMT query per operation pair covers all iterations. In this example, \sys yields a symbolic edge for \code{bar\_data}, covering all \code{K/bK} concrete edges from the previous listing:
\begin{lstlisting}[style=coq,xleftmargin=1em,xrightmargin=1em]
(* Symbolic HB edge: one rule for all K/bK concrete edges *)
Definition HB_bar_data := forall k_a k_w,
  0 <= k_a < K/bK /\ 0 <= k_w < K/bK
  /\ k_a % 2 = k_w % 2
  /\ cnt_a(k_a%2, k_a) <= cnt_w(k_w%2, k_w)
  => HB(bar_data[k_a%2].arrive @ k_a,
        bar_data[k_w%2].wait @ k_w).
\end{lstlisting}
Here \code{k\_a} and \code{k\_w} represent the 
producer's and consumer's loop variables~(lines~\ref{line:666:kp-loop},~\ref{line:666:kc-loop}). The indices \code{k\_a\%2} and \code{k\_w\%2} select the double-buffer slot.
We prove these edges soundly capture the happens-before order.

\para{Data-Race Freedom as SMT Encoding} Provided the symbolic happens-before graph, \sys checks data-race freedom~(DRF) by the standard definition of a data race~\cite{boehm2008foundations, WeakOrdering}: two memory operations race when they access the same address, at least one is a write, and the happens-before relation orders them in neither direction:
\begin{lstlisting}[style=coq,xleftmargin=1em,xrightmargin=1em]
Definition Race(n1,n2) :=
  (is_write(n1) \/ is_write(n2))
  /\ same_addr(n1,n2) /\ ~ HB(n1,n2) /\ ~ HB(n2,n1).
\end{lstlisting}
For each pair of memory operations, \sys encodes \code{Race} as an SMT query and solves it by running multiple solvers in parallel~(\S\ref{section: SMT encoding}).
A satisfying model is a concrete data race counterexample, providing the racing threads, loop iterations, and input parameter values that trigger the race; an unsatisfiable query proves the pair race-free.

For Figure~\ref{fig:buggy_666}, the race nodes are the producer thread's \code{TMA\_LOAD(B\_smem[0])}, denoted as \code{n1}; and the consumer threads' \code{clear(B\_smem[0])}, denoted as \code{n2}. 
\sys's axioms derive the following happens-before edges, as in Figure~\ref{fig:buggy_hb}:
\begin{lstlisting}[style=hb,xleftmargin=1em,xrightmargin=1em]
(* n1 = TMA_LOAD(B_smem[0]) @ kp=0 (line (*@\ref{line:666:tma-b}@*)) *)
HB(n1, bar_data[0].wait @ kc=0)
(* n2 = clear(B_smem[0]) (line (*@\ref{line:666:clear}@*)) *)
HB(n2, bar_unuse.arrive)
HB(bar_unuse.arrive, bar_unuse.wait)
HB(bar_unuse.wait, bar_data[0].wait @ kc=0)
\end{lstlisting}
Both \code{n1} and \code{n2} reach 
\code{bar\_data[0].wait} through the edges above, but no path connects them in either direction: both write \code{B\_smem[0]} and neither happens-before the other, so \sys's solver finds the \code{Race} query satisfiable, i.e., the two memory accesses yield a data race~(the red edge in Figure~\ref{fig:buggy_hb}).

\para{Alias Analysis}
\sys constructs one \code{Race} query per memory operation pair. Solving a query requires an expensive search over the entire 
happens-before graph.
However, we observe that most pairs access disjoint addresses so never race. 
\sys thus checks address disjointness first and skips the search for every pair proved disjoint~(\S\ref{section: address reasoning}).
In real kernels, the alias analysis alone proves most pairs race-free in orders of magnitude less time. Only pairs that have aliased memory addresses require the full query, such as the race in Figure~\ref{fig:buggy_666}.

\para{Functional Constraints}
The above occurrence count inference and alias analysis allow \sys to scale to real-world kernels, but the solver can 
still report spurious races, i.e., \emph{false 
positives}.
The root cause is that a kernel's race freedom can depend on a property of its input parameters that is guaranteed by host-side code and cannot be inferred from the kernel body alone.
\sys lets developers declare such properties as \emph{functional constraints}.
It then adds them as assumptions in SMT queries to rule out these spurious race reports and checks them at every kernel launch~(\S\ref{section: functional constraints}).

\para{Scope}
\sys verifies data-race freedom within a single GPU kernel over shared and global memory.
For synchronization, it currently models only intra-block mechanisms. Cross-block synchronizations, such as grid-wide synchronization~\cite{cuda-guide} and cluster-wide barriers~\cite{nvidia_h100}, are outside the scope.

\begin{table}[t]
\centering
\caption{GPU kernel operations modeled by \sys.} 
\label{tab:ops}
\vspace{-5pt}
\scriptsize
\renewcommand{\code}[1]{\textcolor{mycodegray!90}{\scalebox{0.85}{\texttt{#1}}}}
\setlength{\tabcolsep}{3pt}
\begin{tabularx}{\columnwidth}{@{}lLl@{}}
\toprule
\textbf{Type} & \textbf{Operation~(\code{OpType})} 
               & \textbf{Completed by (Operation)} \\
\midrule
Synchronous  
  & \code{load}, \code{store}
  & itself \\
\midrule
Atomic       
  & \code{atomicAdd/Max/Min/Load/...}
  & itself \\
\midrule
Asynchronous
  & \code{TMA\_LOAD}
  & \code{mbarrier.wait} \\
  \cmidrule(l){2-3}
  & \code{cp.async}, \code{TMA\_STORE}, \code{WGMMA}
  & \code{wait\_group} \\
\midrule
Barrier      
  & \code{mbarrier.arrive/wait} & itself \\
  & \code{commit/wait\_group}  \\
  & \code{\_\_syncthreads} & \\
\bottomrule
\end{tabularx}
\vspace{-10pt}
\end{table}

\vspace{-5pt}
\section{Building the Happens-Before Graph}
\label{section:semantics}
\vspace{-5pt}
\sys builds a happens-before graph over the memory and barrier operations in Table~\ref{tab:ops}.
A node is one execution of an operation by one thread, encoded as a \code{Node} record as follows:
\begin{lstlisting}[style=coq,xleftmargin=1em,xrightmargin=1em]
Record Node := {   (* an operation instance *)
  op     : OpType; (* read | write | arrive | wait | ... *)
  addr   : Addr;   (* accessed memory address *)
  ...              (* control-flow constraints, etc. *)
}.
\end{lstlisting}Here, each operation type (\code{OpType}) corresponds to a family of NVIDIA GPU primitives~\cite{cuda-guide, nvidia_ptx_isa}, classified in the Type column.
A \emph{synchronous} operation takes effect at \emph{issue}, i.e., when its thread executes it.
An \emph{atomic} operation is an indivisible read-modify-write that also takes effect at issue. 
The hardware serializes concurrent atomics to the same address so they never race with each other~\cite{nvidia_ptx_isa}.
An \emph{asynchronous} operation is issued by a thread but executed as if by another~\cite{cuda-guide}. 
Its memory effect becomes visible only at a separate \emph{completion} event, observed by any thread's \code{mbarrier.wait} or the same thread's \code{wait\_group}~\cite{nvidia_ptx_isa}.
A \emph{barrier} operation signals an event~(\code{arrive}, \code{commit\_group}), or blocks its thread until the event happens~(\code{wait}, \code{wait\_group}, \code{\_\_syncthreads})~\cite{nvidia_ptx_isa}.

\sys derives the graph's edges from the axioms below:

\para{Same-Thread Program Order} 
We write $n_1 \prec_{\mathsf{po}} n_2$ when one thread issues node $n_1$ before issuing node $n_2$.
A non-asynchronous $\mathit{n}_1$ happens-before every same-thread node $\mathit{n}_2$ that follows it in program order:
\begin{lstlisting}[style=coq,xleftmargin=1em,xrightmargin=1em]
Axiom Program_Order: forall (n1 n2: Node),
  (n1 <po n2  /\  n1.op notin Async)
  => HB(n1,n2).  (* a happens-before edge: n1 -> n2 *)
\end{lstlisting}
In the Figure~\ref{fig:buggy_666} example, this axiom matches across nodes and produces the following happens-before edges (\code{HB}):
\begin{lstlisting}[style=hb,xleftmargin=1em,
xrightmargin=1em]
(* consumer threads, 0 <= threadIdx.x < 128 *)
HB(clear(B_smem[0]), bar_unuse.arrive)
HB(bar_unuse.arrive, bar_unuse.wait)
HB(bar_unuse.wait,   bar_data[0].wait @ kc=0)
(* producer thread, threadIdx.x >= 128 /\ is_elected *)
HB(bar_free[0].wait, bar_data[0].arrive @ kp=0)
\end{lstlisting}
The axiom excludes asynchronous nodes: they take effect only at their completion.
Such cross-thread ordering comes from the barrier and asynchronous axioms below:

\para{Cross-Thread Barrier Synchronization} 
Modern GPU kernels synchronize threads by mbarriers~\cite{nvidia_h100}. 
Each mbarrier~\code{b} counts down from a constant \emph{expected arrival count} to zero as participating threads call \code{b.arrive()}.
When the countdown reaches zero, \code{b} completes its current \emph{phase} and advances to the next, resetting the countdown.
Each \code{b.wait(p)} blocks the calling thread until \code{b}'s phase \emph{parity} differs from \code{p}.

From the hardware semantics above, we know barrier \code{b}'s phase increases with time, so any \code{b.arrive} happens-before any \code{b.wait} when the \code{b.arrive}'s phase is strictly less than the \code{b.wait}'s.
However, the barrier phase at each node is a runtime value too complicated to reason about precisely: GPU hardware exposes only phase parity, and real-world kernels launch hundreds of concurrent threads that interleave \code{arrive}s and \code{wait}s over control-flows~(Figures~\ref{fig:buggy_666}--\ref{fig:buggy_hb}).

\sys addresses this complexity by estimating the phase of each \code{b} at each \code{b.arrive} and \code{b.wait} with an \emph{occurrence count}: each \code{b.arrive} carries $\cnt_a$, the number of times its thread has arrived on \code{b} through it, and each \code{b.wait} carries $\cnt_w$ likewise.
Writing  $n' \preceq_{\mathsf{po}} n$ when $n'$ precedes $n$ in program order or is $n$ itself: 
\begin{smalleq}
\[
\cnt_a(n) = \sum_{n'\preceq_{\mathsf{po}} n} \mathbf{1}[n'=\mathsf{b.arrive}];\ \ \cnt_w(n) = \sum_{n'\preceq_{\mathsf{po}} n} \mathbf{1}[n'=\mathsf{b.wait}]
\]
\end{smalleq}\sys thus adds a happens-before edge from a thread's one \code{b.arrive} to another's one \code{b.wait} by comparing their occurrence counts, up to an offset \mbox{$\delta_b$}:
\begin{lstlisting}[style=coq,xleftmargin=1em,xrightmargin=1em]
Axiom Barrier_Sync: forall (b: Mbarrier) (n1 n2: Node),
  n1.op = b.arrive  /\  n2.op = b.wait  
  /\ cnt_a(n1) + delta_b <= cnt_w(n2)
  => HB(n1,n2).
\end{lstlisting}
Intuitively, this axiom orders a thread's $k$-th \code{arrive} before another thread's $(k+\delta_b)$-th \code{wait}. Here $\delta_b \in \{0, 1\}$ is the parity argument of the \code{wait}-thread's first \code{b.wait} that captures mbarrier initialization behavior: a barrier's initial parity is $0$, so a first \code{b.wait(0)} blocks until \code{b}'s phase advances~($\delta_b = 0$), whereas a first \code{b.wait(1)} passes, incrementing the occurrence count with no phase advance~($\delta_b = 1$). 

In the Figure~\ref{fig:buggy_666} example, \code{bar\_data}'s first \code{wait(0)} blocks, captured by \mbox{$\delta_b = 0$}. \sys therefore orders the producer's \mbox{$k$-th} arrive before the consumer's $k$-th wait. 
\code{bar\_free}'s first \code{wait(1)} passes, captured by \mbox{$\delta_b = 1$}. Thus \sys orders the consumer's $k$-th arrive before the producer's $(k+1)$-th wait. 
Eventually, \sys provides all edges between the cross-thread \code{arrive}/\code{wait}s, as below: 
\begin{lstlisting}[style=hb,xleftmargin=1em,xrightmargin=1em]
(* bar_data (delta=0): k-th arrive -> k-th wait *)
HB(bar_data[0].arrive @ kp=0, bar_data[0].wait @ kc=0)
HB(bar_data[1].arrive @ kp=1, bar_data[1].wait @ kc=1)
...
(* bar_free (delta=1): k-th arrive -> (k+1)-th wait *)
HB(bar_free[0].arrive @ kc=0, bar_free[0].wait @ kp=2)
HB(bar_free[1].arrive @ kc=1, bar_free[1].wait @ kp=3)
...
\end{lstlisting}
This axiom also captures the behavior of the \code{\_\_syncthreads} barrier, the special case where every thread \code{arrive} once and then \code{wait} once on the same barrier~\cite{nvidia_ptx_isa}.

\para{Cross-Thread Asynchronous Completion}
Modern GPU kernels use asynchronous operations to overlap data movement with computation.
Each asynchronous operation's memory effect becomes visible only at its \emph{completion}.
On NVIDIA GPUs, the completion is tracked by either the \emph{mbarrier-based} or the \emph{async-group} mechanism~\cite{nvidia_ptx_isa}.

For the \emph{mbarrier-based} mechanism, we model the \code{TMA\_LOAD} operation~(Table~\ref{tab:ops}).
A \code{TMA\_LOAD} uses an mbarrier~\code{b} to track its completion.
In each phase, the mbarrier \code{b} expects a declared number of \emph{transaction bytes}, as $\mathsf{expect\_tx(b)}$, from its \code{TMA\_LOAD}s.
It advances its phase only once both bytes and arrivals meet their expected counts.
Therefore, a \code{TMA\_LOAD} completes at the barrier phase when its last byte arrives.
Since phases complete in order, each \code{TMA\_LOAD} happens-before any \code{wait} that observes a later phase than its \emph{last-byte phase}.

As with \code{arrive}/\code{wait}s, ordering a \code{TMA\_LOAD} and a \code{wait} reduces to comparing two runtime phases of the mbarrier \code{b}: the \code{TMA\_LOAD}'s last-byte phase, and the \code{wait}'s phase.
Recall that a \code{wait}'s phase is estimated by its occurrence count $\cnt_w$.
\sys estimates the \code{TMA\_LOAD}'s last-byte phase similarly, by a \emph{weighted} occurrence count $\cnt_{tma}$.
Each \code{TMA\_LOAD} node is weighted by the bytes it transfers, as a fraction of a phase's expected bytes, and rounded up to its phase index:
\begin{smalleq}
\[
\cnt_{tma}(n) = \left\lceil \sum_{n'\,\preceq_{\mathsf{po}}\, n} \mathbf{1}[n'=\mathsf{TMA\_LOAD(b)}]\cdot\frac{\mathsf{bytes}(n')}{\mathsf{expect\_tx(b)}} \right\rceil
\]
\end{smalleq}Intuitively, $\cnt_{tma}(n)$ is $n$'s own thread's view of \code{b}'s phase: which phase its cumulative transferred bytes belong to.
This local $\cnt_{tma}(n)$ soundly estimates the true last-byte phase.
\sys then adds a happens-before edge from a thread's one \code{TMA\_LOAD} to another's one \code{b.wait} by comparing their counts, up to the same offset $\delta_b$:
\begin{lstlisting}[style=coq,xleftmargin=1em,xrightmargin=1em]
Axiom TMA_LOAD_Complete: forall (b: Mbarrier) (n1 n2: Node),
  n1.op = TMA_LOAD(b)  /\  n2.op = b.wait
  /\ cnt_tma(n1) + delta_b <= cnt_w(n2)
  => HB(n1,n2).
\end{lstlisting}
In the Figure~\ref{fig:buggy_666} example, each phase of mbarrier \code{bar\_data[i]} expects the bytes from two operations: one \code{TMA\_LOAD(A\_smem)} loading \code{bM*bK*2} bytes and one \code{TMA\_LOAD(B\_smem)} loading \code{bK*bN*2} bytes~(lines~\ref{line:666:expect-tx}--\ref{line:666:tma-b}). 
Thus, the producer's $k$-th \code{TMA\_LOAD(A\_smem)} and \code{TMA\_LOAD(B\_smem)} deliver the bytes of \code{bar\_data[i]}'s $k$-th phase. 
The consumer's $k$-th \code{wait} blocks until that phase completes, so \sys orders both \code{TMA\_LOAD}s before it~($\delta_b = 0$):
\begin{lstlisting}[style=hb,xleftmargin=1em,xrightmargin=0em]
(* bar_data[0]: phase = 0 *)
HB(TMA_LOAD(A_smem[0]) @ kp=0, bar_data[0].wait @ kc=0)
HB(TMA_LOAD(B_smem[0]) @ kp=0, bar_data[0].wait @ kc=0)
(* bar_data[0]: phase = 1 *)
HB(TMA_LOAD(A_smem[0]) @ kp=2, bar_data[0].wait @ kc=2)
HB(TMA_LOAD(B_smem[0]) @ kp=2, bar_data[0].wait @ kc=2)
...
\end{lstlisting}
\para{Same-Thread Asynchronous Completion}Besides the mbarrier-based \code{TMA\_LOAD}, we model asynchronous operations that complete with \emph{async-group}s. 
As in Table~\ref{tab:ops}, they include \code{cp.async} that copies from global to shared memory; \code{TMA\_STORE} that copies from shared to global memory via the TMA; and \code{WGMMA} that multiplies matrices by the Tensor Core.

Under the async-group mechanism, a \code{commit\_group} commits the thread's prior asynchronous operations into a thread-local \emph{async-group}.
A \code{wait\_group(N)} blocks the thread until only $N$ or fewer of its most recent groups are pending~\cite{nvidia_ptx_isa}.
Therefore, an asynchronous operation happens-before a same-thread \code{wait\_group(N)} whenever more than $N$ \code{commit\_group}s lie between them.
The async-groups are thread-local, so \sys adds these edges by counting \code{commit\_group} alone, without estimating any barrier phase.

\para{Transitivity} The axioms above provide only happens-before edges. 
The happens-before relation is their \emph{transitive closure}:
\begin{lstlisting}[style=coq,xleftmargin=1em,xrightmargin=1em]
Axiom Transitivity : forall (n1 n2 n3 : Node),
  HB(n1,n2)  /\  HB(n2,n3) => HB(n1,n3).
\end{lstlisting}
In Figure~\ref{fig:buggy_666} example, the transitivity composes the consumer's program-order and \code{arrive}--\code{wait} edges into a path \code{clear} $\to$ \code{bar\_unuse.arrive} $\to$ \code{bar\_unuse.wait} $\to$ \code{bar\_data[0].wait}. Because no path joins the \code{clear} and the producer's \code{TMA\_LOAD}, the two stay unordered and \sys reports the race.
\vspace{-3pt}
\section{Well-Formedness and Soundness}
\label{section: conditions}
\label{section: wf conditions}
The five well-formedness conditions serve two distinct roles in \sys. First, \textsc{Write-Independence} ensures that each thread issues the same sequence of synchronization operations under every thread interleaving, making each node's occurrence count interleaving-independent and thus statically inferable. 
Second, the remaining four conditions constrain how these operations advance and observe mbarrier phases, allowing \sys to soundly estimate runtime barrier phases with static occurrence counts.
The five conditions are:
\begin{enumerate}[label=\arabic*., itemsep=1pt,leftmargin=*]
\item \textsc{Write-Independence}: The control-flow and synchronization arguments are independent of the kernel's writes.
\item \textsc{Exact-Arrival-Count}: Each barrier's expected arrival count equals the number of threads that can arrive at it.
\item \textsc{Parity-Correctness}: Each thread's successive \code{wait}s on the same barrier carry alternating parity arguments.
\item \textsc{Exact-Copy-Bytes}: In every phase, each barrier's expected transaction bytes equal the total bytes issued by its \code{TMA\_LOAD}(s) during that phase.
\item \textsc{Exact-Participation}: Each barrier receives exactly one arrival from each participating thread in every phase.
\end{enumerate}
\vspace{1pt}
\textbf{\textsc{Write-Independence}} requires each branch condition, loop bound, and synchronization argument to be independent of the kernel's writes. The example kernel below violates \textsc{Write-Independence} because the branch depends on \code{mask} that is written by the kernel's thread $0$:

{{\lstset{linebackgroundcolor={%
  \ifnum\value{lstnumber}=4 \color{posbg}\fi
  }
}
\begin{lstlisting}[style=tilelang,xleftmargin=1em,xrightmargin=1em]
__shared__ int mask;
if (threadIdx.x == 0)
  mask = 1;  // a kernel write
if (mask)    // branch reads that write
  bar.arrive();
\end{lstlisting}}
\textsc{Write-Independence} ensures that each thread's sequence of synchronization operations is the same across all executions, so each operation's occurrence count is \emph{interleaving-independent} and therefore can be statically inferred. 
In contrast, in the counterexample above, whether issuing an \code{arrive} depends on whether each thread's read of \code{mask} sees thread~$0$'s write. So its occurrence count $\cnt_a$ depends on interleavings and cannot be statically inferred.
\textsc{Write-Independence} allows data-dependent control flow, as long as the data is not written during execution.
For example, Figure~\ref{fig:buggy_666}'s kernel satisfies the condition while its branches still depend on \code{threadIdx.x}~(lines~\ref{line:666:if-tidx}--\ref{line:666:if-elect}) to achieve warp specialization.

In practice, \sys{} checks \textsc{Write-Independence} with a taint analysis~\cite{newsome2005dynamic}: the sources are the kernel's writes; the sinks are the branch conditions, loop bounds, and synchronization arguments.
\textsc{Write-Independence} holds if and only if no tainted value reaches a branch condition, a loop bound, or a synchronization argument.

\vspace{3pt}
\textbf{\textsc{Exact-Arrival-Count}} requires each barrier's \emph{expected arrival count} to equal the number of threads that reach an \code{arrive} at it. Recall that the expected arrival count is a constant value set at each barrier's initialization. 
The example kernel below violates \textsc{Exact-Arrival-Count} because the barrier expects $64$ arrivals, but only $32$ threads participate:
{
{\lstset{linebackgroundcolor={%
  \ifnum\value{lstnumber}=3 \color{posbg}\fi
  }
}\begin{lstlisting}[style=tilelang,xleftmargin=1em,xrightmargin=1em]
mbarrier_init(b,64); // expect 64 arrivals per-phase
for (int k = 0; k < N; ++k)
  if (threadIdx.x < 32) // 32 threads participate
    b.arrive();(*@\label{line:wf-eac:arrive}@*)
\end{lstlisting}}In practice, \sys checks \textsc{Exact-Arrival-Count} by symbolically traversing the kernel program and resolving the thread-related constraints of each \code{arrive} node. 
For the counterexample above, the only \code{b.arrive} node~(line~\ref{line:wf-eac:arrive}) has one thread condition \code{threadIdx.x<32}, over the unsigned \code{threadIdx.x}. 
\sys{} resolves it to $32$ threads while barrier \code{b} expects $64$ arrivals, thereby detecting the violation.

\vspace{3pt}
\textbf{\textsc{Parity-Correctness}} requires each thread's successive \code{wait}s on the same barrier to carry alternating parity arguments.
The example kernel below violates \textsc{Parity-Correctness} because thread $0$ \code{wait}s on \code{bar} with parity $0$ every iteration.
{
{\lstset{linebackgroundcolor={%
  \ifnum\value{lstnumber}=3 \color{posbg}\fi
  }
}\begin{lstlisting}[style=tilelang,xleftmargin=1em,xrightmargin=1em]
for (int k = 0; k < K; ++k)
  if (threadIdx.x == 0)
    bar.wait(0);   // parity never flips
\end{lstlisting}}
\textsc{Parity-Correctness} ensures each thread's $(k+\delta_b)$-th \code{wait} blocks until the barrier reaches at least phase $k$.
Thus, \sys estimates the barrier phase of each $k$-th \code{wait} to be at least $\cnt_w - \delta_b = k - \delta_b$ from its per-thread view.
In practice, \sys symbolically traverses the kernel to check each \code{wait}'s parity argument equals $(\cnt_w + \delta_b - 1) \%2$: starting from the initial parity $\delta_b$~(\S\ref{section:semantics}), the argument flips at each successive \code{wait}. 

\vspace{3pt}
\textbf{\textsc{Exact-Copy-Bytes}} requires that in every phase, each barrier's expected transaction bytes equal the total bytes issued by its \code{TMA\_LOAD}(s) during that phase.
The kernel below violates \textsc{Exact-Copy-Bytes} because the \code{TMA\_LOAD} transfers $32$\,KB while the barrier expects only $16$\,KB per phase.
The barrier \code{bar}'s expected arrival count is declared by \code{mbarrier\_init}~(line~\ref{line:wf-ecb:init}) and the expected bytes for phase $0$ are declared by \code{expect\_tx}~(line~\ref{line:wf-ecb:expect}):
{
{\lstset{linebackgroundcolor={%
  \ifnum\value{lstnumber}=2 \color{posbg}\fi
  \ifnum\value{lstnumber}=3 \color{posbg}\fi
  }
}
\begin{lstlisting}[style=tilelang,xleftmargin=1em,xrightmargin=1em]
mbarrier_init(bar, 1); // expect 1 arrival per phase(*@\label{line:wf-ecb:init}@*)
bar.expect_tx(16384);  // expect 16 KB per phase(*@\label{line:wf-ecb:expect}@*)
TMA_LOAD(smem, gmem, 32768, bar);  // transfer 32 KB
bar.arrive();
bar.wait(0);           // phase 0 complete
\end{lstlisting}}
\textsc{Exact-Copy-Bytes} ensures that a phase completes only after every byte issued during it has arrived.
In the kernel above, the barrier \code{bar} instead completes phase $0$ when the first $16$ KB arrive. It advances to the next phase $1$ while the remaining half of \code{smem}~($16$ KB) is still in flight.

The definition above is the \emph{semantic form} of \textsc{Exact-Copy-Bytes}, stated over runtime phases for clarity.
In practice, \sys checks its \emph{syntactic form} on GPU kernel code: on each code path, between two consecutive \code{wait}s, each barrier's \code{expect\_tx}s and \code{TMA\_LOAD}s have equal byte-argument sums:
{
\centering
\includegraphics[width=\linewidth]{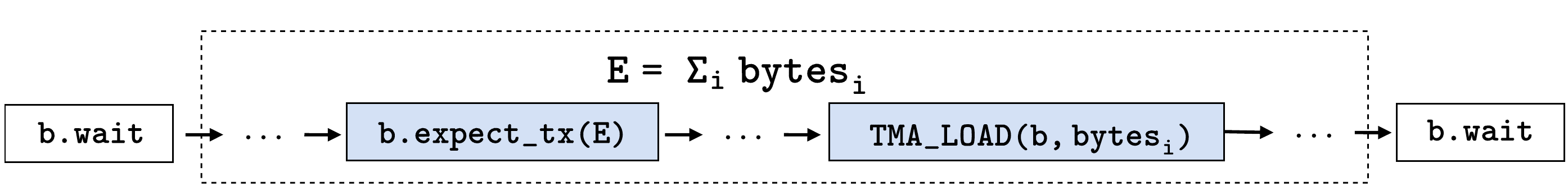}
}
We prove the syntactic form implies the semantic form.
For example, in Figure~\ref{fig:buggy_666}'s producer code~(lines~\ref{line:666:kp-loop}--\ref{line:666:data-arrive}), between two consecutive \code{bar\_free} \code{wait}s, the \code{bar\_data[kp\%2]}'s \code{expect\_tx} declares \code{(bM*bK+bK*bN)*2} bytes~(line~\ref{line:666:expect-tx}), and two \code{TMA\_LOAD}s' byte arguments are exactly \code{(bM*bK*2)} and \code{(bK*bN*2)}~(lines~\ref{line:666:tma-a}-\ref{line:666:tma-b}). So the kernel satisfies \textsc{Exact-Copy-Bytes}.

\vspace{3pt}
\textbf{\textsc{Exact-Participation}} requires each barrier to receive exactly one arrival from each participating thread in each phase. 
The example kernel below violates \textsc{Exact-Participation} because thread $0$ can arrive twice in phase $0$, and the barrier can complete the phase on thread $0$'s two arrivals alone, before thread $1$ arrives at all:
{\lstset{linebackgroundcolor={
\ifnum\value{lstnumber}=4 \color{posbg}\fi
\ifnum\value{lstnumber}=8 \color{posbg}\fi
}
}
\begin{lstlisting}[style=tilelang,xleftmargin=1em,xrightmargin=1em]
mbarrier_init(bar, 2); // 2 participating threads
if (threadIdx.x == 0) {
  bar.arrive();
  bar.arrive(); // arrives twice in phase 0
} else if (threadIdx.x == 1) {
  bar.arrive();
}
bar.wait(0);  // may return before thread 1 arrives
\end{lstlisting}}
\textsc{Exact-Participation} and \textsc{Exact-Arrival-Count} together ensure that each thread's $k$-th arrival is received in the barrier's $k$-th phase, never in an earlier or a later phase.
Thus, \sys estimates the barrier phase of each $k$-th \code{arrive} to be at most $\cnt_a - 1 = k - 1$ from its per-thread view.
Similarly, \textsc{Exact-Participation} together with \textsc{Exact-Copy-Bytes} ensures \sys can use its weighted occurrence count $\cnt_{tma}$ to estimate the last-byte phase.

Similar to \textsc{Exact-Copy-Bytes}, the above definition of \textsc{Exact-Participation} is also the semantic form, stated over runtime phases for clarity.
In practice, \sys syntactically checks that each mbarrier's \code{arrive}s follow one of two patterns on every code path:~(1) the \code{arrive} strictly alternates with same-barrier \code{wait}s, starting with an \code{arrive}:

{
\centering
\includegraphics[width=\linewidth]{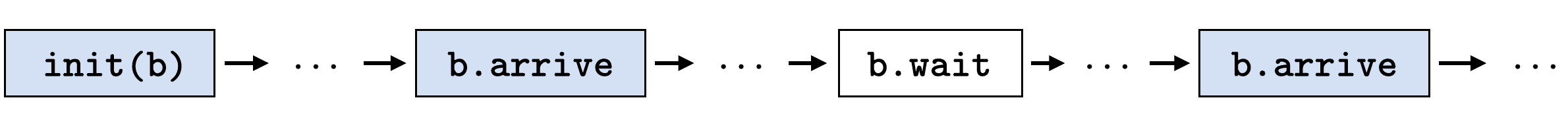}
}
\noindent(2) the \code{arrive} strictly alternates with another-barrier \code{wait}s~(with $\delta_{b_0} + \delta_{b_1} \le 1$), starting with \code{wait}.
This case matches barriers \code{bar\_data} and \code{bar\_free} in Figures~\ref{fig:buggy_666}--\ref{fig:buggy_hb} and barrier \code{b[1]} below:

{
\centering
\includegraphics[width=\linewidth]{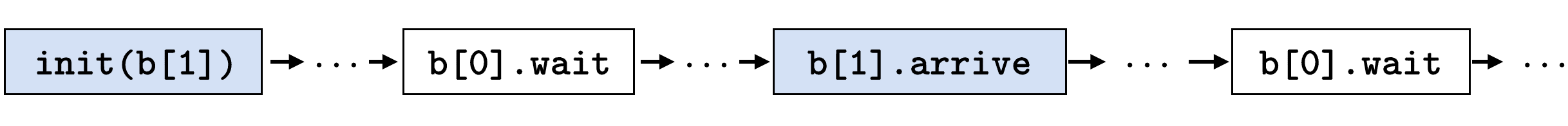}
}
We also prove this syntactic form implies the semantic form of \textsc{Exact-Participation}~(\S\ref{section: manual efforts}).

The above five well-formedness conditions accept most synchronization patterns in modern GPU kernels, including the producer--consumer mbarriers of warp specialization, the multi-stage barriers of software pipelining, block-wide \code{\_\_syncthreads}, and their combinations.
In evaluation, all 345 real-world GPU kernels are proved to be well-formed~(\S\ref{section: benchmark verification}).
We discuss limitations of well-formedness conditions in \S\ref{section: limitation}.

\para{Soundness}
\label{section: soundness}
We prove that every derived happens-before edge is \emph{sound}, i.e., the happens-before axiom holds in all executions of any well-formed kernel. 
The program-order and transitivity hold by construction. 
The barrier and asynchronous axioms are proven sound by Theorems~\ref{thm:barrier}--\ref{thm:async} below.
\begin{theorem}
\label{thm:barrier}
For a well-formed GPU kernel, every happens-before edge derived by the barrier synchronization axiom (\S\ref{section:semantics}) holds in every execution.
\end{theorem}
\begin{theorem}
\label{thm:async}
For a well-formed GPU kernel, every happens-before edge derived by the two asynchronous completion axioms~(\S\ref{section:semantics}) holds in every execution.
\end{theorem}
\noindent We mechanized the full proof in Rocq. Appendix~\ref{app:proofs} provides proof sketches.

\begin{figure}[t]
\centering
{\footnotesize
\begin{tabular}{@{}l@{\quad}l@{}}
(\textsc{Arrive}) & $\cnt_a[\mathtt{e.arrive()}]
  = \mathbf{1}[b = e]$ \\[4pt]
(\textsc{Seq}) & $\cnt_a[P_1 \mathbin{;} P_2]
  = \cnt_a[P_1] + \cnt_a[P_2]$ \\[4pt]
(\textsc{Branch}) & $\cnt_a[\mathtt{if}~c~\mathtt{then}~P_1~\mathtt{else}~P_2]
  = \textsc{Ite}(c,\; \cnt_a[P_1],\; \cnt_a[P_2])$ \\[4pt]
(\textsc{Loop}) & $\cnt_a[\mathtt{for}~k < L \mathbin{:} P]
  = \displaystyle\sum_{k=0}^{L-1} \cnt_a[P]$
\end{tabular}
}
\caption{Definition of the arrive count $\cnt_a[P]$ of program fragment~$P$ on barrier~$b$, by structural recursion.}
\label{fig:cntrules}
\vspace{-5pt}
\end{figure}
\section{Closed-Form Count Inference}
\label{section: loop inv}
Building the happens-before graph requires each operation's occurrence count to estimate barrier phases~(\S\ref{section:semantics}). However, the challenge is that for an arbitrary kernel, an operation's occurrence count per se can depend on thread interleaving, creating a circular dependency: the kernel's control flow (e.g., loop bounds, branch conditions) may depend on shared memory whose contents vary across thread interleavings.

We first prove that the occurrence count of each node in the kernel is \emph{interleaving-independent} if the kernel satisfies \textsc{Write-Independence}, thereby breaking this circular formal-reasoning dependency. We mechanize it in Rocq.
\begin{theorem}
\label{thm:no-interleaving} For a kernel satisfying \textsc{Write-Independence}, every node's occurrence count is interleaving-independent.
\end{theorem} 
\noindent 
By Theorem~\ref{thm:no-interleaving}, occurrence counts do not depend on thread interleaving and are therefore determined by the kernel's program structure alone~\cite{mazurkiewicz1977concurrent, allforonce}. 
\sys then computes them by structural recursion: Figure~\ref{fig:cntrules} computes the arrive count $\cnt_a[P]$ of a program fragment~$P$ on barrier~$b$.
Each node's occurrence count $\cnt_a(b, k)$ is the sum of $\cnt_a[P]$ over all program fragments~$P$ the thread has executed up to that node.

As an example, in the producer loop of Figure~\ref{fig:buggy_666}~(line~\ref{line:666:data-arrive}), each iteration arrives on \code{bar\_data[kp\%2]}.
By Rule~\textsc{Arrive}, the loop body produces $\mathbf{1}[b = kp \% 2]$ arrives per iteration: $1$ when $b$ equals the target slot, and $0$ otherwise.
The occurrence count at iteration $kp$ is:
\begin{smalleq}
\[
\cnt_a(b, kp) = \sum_{i=0}^{kp} \mathbf{1}[b = i \% 2] = \lfloor (kp + 2 - b)/2 \rfloor
\]
\end{smalleq}which is exactly the \code{cnt\_a} declared in \S\ref{section: overview}.
The other rules only propagate counts (\textsc{Seq} adds, \textsc{Branch} selects).
This generalizes to $S$-stage buffers with slot $k \% S$, covering every kernel in our evaluation.
Lastly, \sys verifies each inferred occurrence count by encoding its inductive step as an SMT query and solving it.
For this count, the base 
case is $\cnt_a(b, 0) = \mathbf{1}[b = 0 \% 2]$ and the inductive 
step is: \begin{smalleq}
\[
\forall b, k{:}\; \cnt_a(b, k{+}1) = 
\cnt_a(b, k) + \mathbf{1}[b = (k+1)\% 2]
\]
\end{smalleq}\sys infers the count of \code{wait} and others likewise.

For asynchronous copies, the count $\cnt_{tma}$ is inferred the same way: \sys{} weights each \code{TMA\_LOAD} on barrier $e$ by $\mathbf{1}[b=e] \cdot \mathsf{bytes}/\mathsf{expect\_tx}(b)$, applies the \textsc{Seq}, \textsc{Branch}, and \textsc{Loop} rules unchanged, and takes the ceiling.

\begin{figure}
\begin{lstlisting}[style=coq,xleftmargin=1em,xrightmargin=1em,numbers=left, numberstyle=\tiny\color{cmt}, numbersep=6pt
]
(* Node: Sec.3; ts: Per-node Timestamp *)(*@\label{line:smt:op-b}@*)
Definition ts : Node -> nat.(*@\label{line:smt:ts}@*)
Definition HB(n1,n2) := ts(n1) < ts(n2).(*@\label{line:smt:hb}@*)

(* Edge: Inferred from Barrier_Sync (Sec.3) *)
(assert (forall b ka kw,(*@\label{line:smt:axiom-a}@*)
   cnt_a(b, ka) + delta_b <= cnt_w(b, kw)
   => HB(bar_data[b].arrive @ ka,
         bar_data[b].wait @ kw)))(*@\label{line:smt:axiom-b}@*)
(* ... Program-Order and other axioms ... *)

(* Race: same address, >= 1 write(s), unordered (Sec.2) *)(*@\label{line:race:begin}@*)
Definition Race(n1,n2) :=
  (is_write(n1) \/ is_write(n2))
  /\ same_addr(n1,n2) /\ ~ HB(n1,n2) /\ ~ HB(n2,n1).(*@\label{line:race:end}@*)
  
(assert (Race(TMA_LOAD(B_smem[0], ...) @ kp=0,(*@\label{line:smt:race-a}@*)
              clear(B_smem[0]))))(*@\label{line:smt:race-b}@*)
(check-sat)   (* sat => race; unsat => race-free *)(*@\label{line:smt:checksat}@*)
\end{lstlisting}
\vspace{-10pt}
\caption{Encoding Figure~\ref{fig:buggy_666}'s race pair as SMT query.}
\label{fig:smt}
\end{figure}

\vspace{-3pt}
\section{Verifying Data-Race Freedom with SMT}
\label{section: SMT-based verification}
This section presents the SMT encoding of the happens-before relation and data-race freedom~(\S\ref{section: SMT encoding}), memory alias analysis for reducing SMT solving cost~(\S\ref{section: address reasoning}), and functional constraints for reducing spurious races in the SMT model~(\S\ref{section: functional constraints}).
\subsection{SMT Encoding}
\label{section: SMT encoding}
Figure~\ref{fig:smt} shows how \sys encodes the GPU kernel's symbolic happens-before graph and data-race freedom property to SMT queries, using the write--write race example of Figure~\ref{fig:buggy_666}.

First, to encode the happens-before relation, \sys assigns each node an integer timestamp $\mathsf{ts}$~(line~\ref{line:smt:ts}, Figure~\ref{fig:smt}). Every happens-before edge $n_1 \rightarrow n_2$ in the graph constrains the node timestamps as $\mathsf{ts}(n_1) < \mathsf{ts}(n_2)$~(line~\ref{line:smt:hb}).
The key benefit of this integer encoding is that \code{Transitivity}~(\S\ref{section:semantics}) comes for free: \sys only needs to encode the directly-derived happens-before edges~(e.g. \code{Barrier\_Sync} in lines~\ref{line:smt:axiom-a}--\ref{line:smt:axiom-b}), and integer ordering implicitly captures the transitive closure.

Second, to verify data-race freedom, \sys constructs an SMT query for each pair of memory-access nodes in the graph~(lines~\ref{line:smt:race-a}--\ref{line:smt:checksat}). 
Each query encodes all happens-before constraints and the corresponding \code{Race} condition~(lines~\ref{line:race:begin}--\ref{line:race:end}, also \S\ref{section: overview}).
A satisfiable query yields a concrete race example.
If all such queries are unsatisfiable, the kernel is race-free.

\para{Harmful and Benign Races} 
\sys follows the standard race definition to encode SMT queries~\cite{boehm2008foundations,WeakOrdering}.
In practice, a data race may not corrupt the computation result under any interleaving the memory model permits. 
Such a race is not considered a \emph{harmful race} but a \emph{benign race}~\cite{portend}.
A common benign pattern in GPU kernels is the \emph{same-value write race}. For example, in TileKernels's \code{per\_token\_cast} kernel:
{
\lstset{linebackgroundcolor={%
    \ifnum\value{lstnumber}=2  \color{posbg}\fi
    }
}
\begin{lstlisting}[style=tilelang]
sf = AllReduce<Max>(...)  // same-value across threads
out_sf[threadIdx.x/8] = sf // same-value write race
\end{lstlisting}}
Threads \code{0} and \code{1} both write to \code{out\_sf[0]} with the same value, so the result \code{out\_sf} is the same regardless of write order.
\sys still reports benign races because it targets data-race freedom.
We classify the benign races found in evaluation~(\S\ref{section: bug finding}).
\vspace{-15pt}
\subsection{Memory Alias Analysis}
\label{section: address reasoning}
\vspace{-3pt}
\para{Motivation}
The performance bottleneck in SMT solving is that the \code{Race} encoding fuses \code{same\_addr} and \code{HB} into a single query~(lines~\ref{line:smt:race-a}--\ref{line:smt:race-b}, Figure~\ref{fig:smt}).
Here \code{same\_addr} is quantifier-free bit-level arithmetic that a bit-vector solver decides in milliseconds~\cite{z3, ganesh2007decision}.
In contrast, deciding \code{HB}'s satisfiability requires reasoning about hundreds of symbolic happens-before axioms.
The solver will instantiate each axiom's quantifiers, often triggering an \emph{e-matching explosion}~\cite{de2007efficient} and a slowdown.
When the \code{same\_addr} and \code{HB} are fused together, the solver cannot isolate the cheap \code{same\_addr}. It decides the fused \code{Race} query as a whole, so SMT solvers will be trapped in solving \code{HB}.
Each query then costs as much as checking \code{HB}, even when an unsatisfiable \code{same\_addr} alone would prove the pair race-free orders of magnitude faster.

\para{Solution}
\sys first checks \code{same\_addr} alone as a \emph{memory alias analysis}. 
This check is quantifier-free, so the SMT solver decides it in milliseconds under the quantifier-free bit-vector theory~\cite{ganesh2007decision}.
If solvers prove \code{same\_addr} to be always unsatisfiable, then it indicates that the two memory operations' addresses will never conflict. 
Thus, \sys soundly verifies the pair race-free and never builds and proves the entire \code{Race} query.
Only same-address memory operation pairs require solving the entire \code{Race} query.
\vspace{-3pt}
\subsection{Functional Constraints}
\label{section: functional constraints}
\vspace{-3pt}
\para{Motivation}
\sys can still report a spurious race when a kernel relies on a constraint over its input parameters that cannot be inferred from source.
For example, DeepSeek's MoE routing kernel \code{expand\_to\_fused}~\cite{deepseekTileKernels} gives each thread block one \code{token} and writes it to a router-chosen expert \code{slot[i]}:
{\lstset{linebackgroundcolor={\ifnum\value{lstnumber}=2 \color{posbg}\fi}}
\begin{lstlisting}[style=tilelang]
i = t2p[blockIdx.x];         // injective t2p mapping
slot[i] = token[blockIdx.x]; // spurious race
\end{lstlisting}}
Here, the write index \code{i} for each block is decided by an input tensor mapping \code{t2p}, which maps each block index \code{blockIdx.x} to an expert \code{slot} index \code{i}, as shown below:

{
\centering
\includegraphics[width=\linewidth]{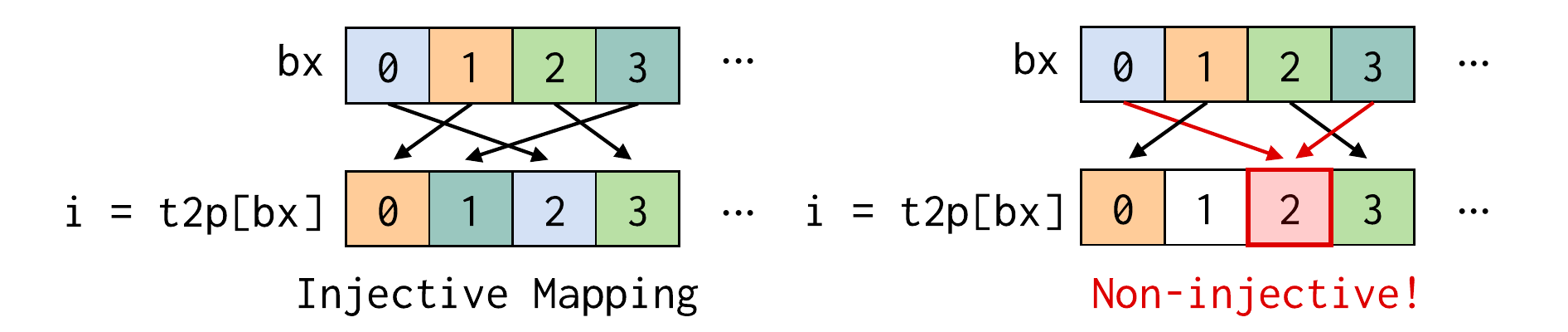}
}
Without any constraint, \code{t2p} may map two block indices to the same \code{i}, causing an inter-block write--write race, as in the figure above. 
In practice, this race never occurs, because the host-side code builds \code{t2p} to be \emph{injective}, mapping every \code{blockIdx.x} to a distinct slot index \code{i}.
This injectivity property holds on input \code{t2p}, thus cannot be inferred from kernel body code alone.
\sys models each input parameter as an unconstrained symbol; so the solver can pick a colliding \code{t2p} and report a spurious race that never happens in real execution.

\para{Solution}
\sys allows declaring \emph{functional constraints} over input parameters at the top of the kernel body by a \code{T.assert} primitive.
The declarations are used for verification and checking only; they do not affect the kernel's execution behavior.
The above injectivity on \code{t2p} can be declared as:
\begin{lstlisting}[style=coq,xleftmargin=1em,xrightmargin=1em]
T.assert(forall i j, i != j => t2p[i] != t2p[j])
\end{lstlisting}
\sys encodes each declaration as an assertion in every SMT query, thus removing spurious races by ruling out the interpretations that make \code{t2p} non-injective.
\sys also checks each assertion against the actual inputs at every kernel launch and rejects launching with any violation.

%% file: sections/eval.tex
\vspace{-5pt}
\section{Evaluation} 
\label{section: evaluation}
\vspace{-3pt}
We answer the following questions: 
(1) Does \sys scale to modern GPU kernels?~(\S\ref{section: benchmark verification});
(2) Can \sys discover real races?~(\S\ref{section: bug finding});
(3) How does \sys compare to other verifiers?~(\S\ref{section: sota comparison});
(4) How much manual effort does \sys require?~(\S\ref{section: manual efforts});
(5) How critical are the \sys optimization techniques, both individually and in combination?~(\S\ref{section: runtime})
\begin{figure}[t]
  \centering
  \includegraphics[width=\linewidth]{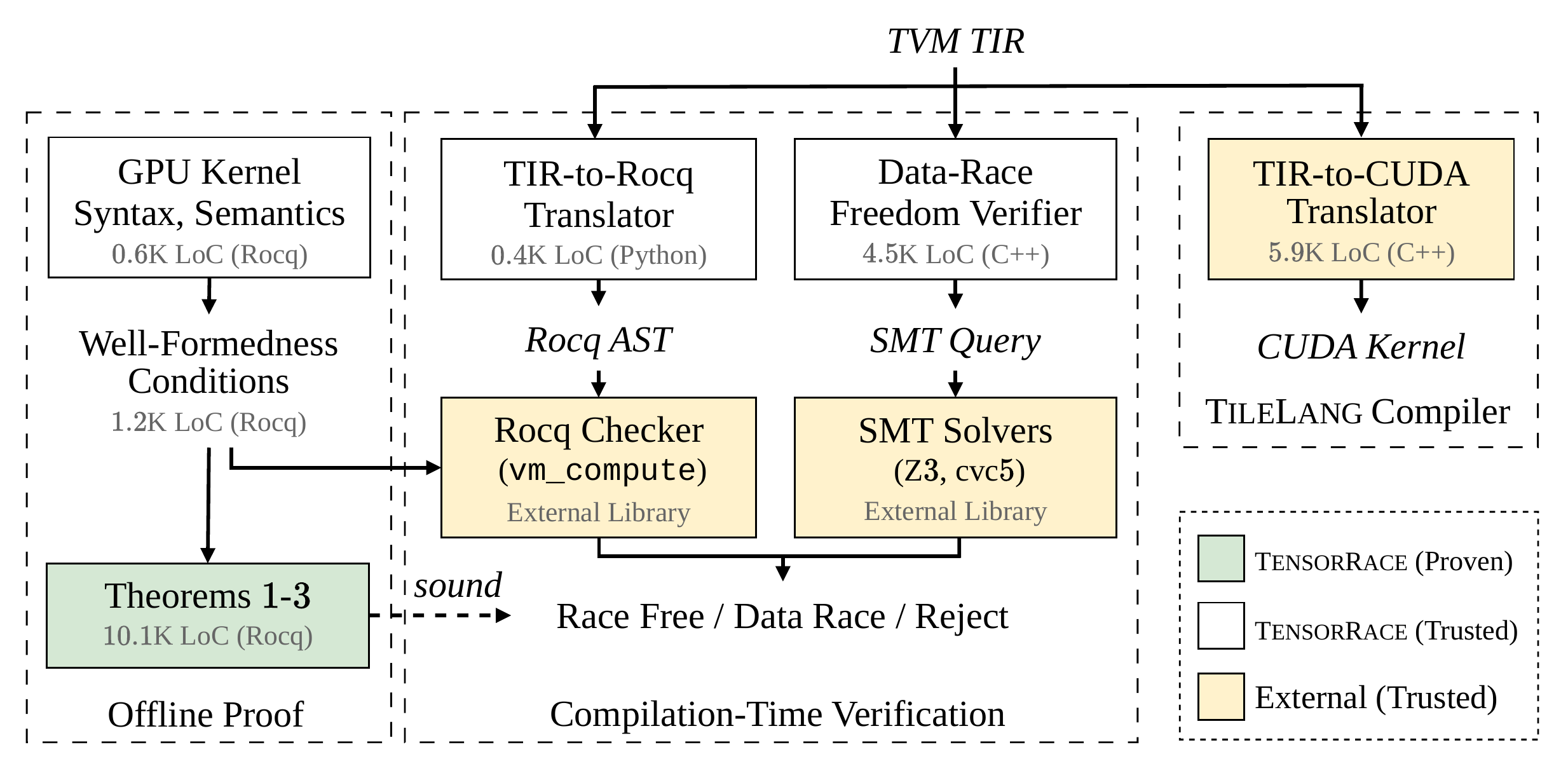}
  \vspace{-20pt}
  \caption{Implementation Overview.}
  \label{fig:impl}
\vspace{-15pt}
\end{figure}

\para{Prototype Implementation}
Figure~\ref{fig:impl} provides an overview of the \sys implementation.
It uses TVM TIR~\cite{tvm} as input and reports race freedom, a data race counterexample, or a rejection when the kernel is not well-formed.
First, an offline effort includes the definitions of the GPU kernel syntax, semantics in 0.6K lines of code~(LoC), well-formedness conditions in 1.2K~LoC, and soundness proofs of Theorems~\ref{thm:barrier}--\ref{thm:no-interleaving} in 10.1K~LoC.
All proofs are mechanized in Rocq.
Second, for compilation-time verification, a 0.4K-LoC TIR-to-Rocq translator converts each kernel's TIR into a Rocq AST.
All well-formedness conditions are syntactically checked on the AST by \code{vm\_compute}, Rocq's term evaluator~\cite{vmcompute}. 
Third, a 4.5K-LoC symbolic verifier constructs the happens-before graph and SMT queries.
Lastly, a 5.9K-LoC translator of \tilelang~\cite{wang2026tilelang} emits the CUDA kernel from the same TIR.

\para{Trusted Computing Base} 
First, we trust the NVIDIA GPU memory model documented in the PTX specifications~\cite{nvidia_ptx_isa}, and assume our kernel semantics to be consistent with it.
Second, we trust the 0.4K-LoC TIR-to-Rocq translator, 4.5K-LoC verifier, and \tilelang's 5.9K-LoC TIR-to-CUDA translator~(Figure~\ref{fig:impl}). 
Third, we trust the results of Rocq~\cite{the_rocq_development_team_2025_17473943}, Z3~\cite{z3} and \textsc{cvc5}~\cite{cvc5}.
All functional constraints are checked to be satisfied at runtime, so outside the trusted computing base.

\para{Experimental Setup}
All experiments were run on a workstation with a 16-core AMD Ryzen 9 9950X CPU and 128\,GB of RAM, running Ubuntu 20.04 with Linux kernel 6.18. 
We compile all kernels to TVM TIR with \tilelang~v0.1.12.
\sys solves each SMT query with Z3 4.15.4 and \textsc{cvc5} 1.3.3 in parallel, under a three-minute per-query timeout.

\begin{table}[t]
\centering
\caption{Real-World GPU kernels verified by \sys.}
\label{tab:benchmarks}
\vspace{-5pt}
\scriptsize
\setlength{\tabcolsep}{1.2pt}
\begin{tabular}{@{}lllrr@{}lr@{~}l@{}}
\toprule
\textbf{Library} & \textbf{Model (\# kernels)}
& \textbf{Abbr.}
& \makecell[r]{\textbf{Impl.}\\\textbf{LoC}}
& \multicolumn{2}{r}{\makecell[r]{\textbf{Verif.}\\\textbf{Time}}}
& \multicolumn{2}{c@{}}{\makecell[c]{\textbf{Verification}\\\textbf{Result}}} \\
\midrule
\multirow{13}{*}{\makecell[l]{\tilelang~\cite{wang2026tilelang}\\(107 kernels)}}
  & DeepSeek V4 (5)~\cite{deepseekai2026deepseekv4}    & LV4 & 0.4K & 0&m25s & \textbf{1} & \textbf{Harmful Race} \\
  & DeepSeek V3.2 (13)~\cite{deepseekai2025deepseekv32pushingfrontieropen} & LV32 & 1.8K & 1&m59s & 1 & Benign Race \\
  & DeepSeek NSA (4)~\cite{deepseekNSA}                & LNS & 0.9K & 3&m03s & & DRF \\
  & DeepSeek V3 (5)~\cite{deepseekai2025deepseekv3technicalreport} & LV3 & 0.9K & 32&m26s & & DRF \\
  & Qwen3.6 (8)~\cite{qwen3.6-27b}                    & LQ & 1.1K & 2&m31s & & DRF \\
  & Kimi Linear (11)~\cite{team2510kimi}               & LKL & 1.6K & 2&m39s & \textbf{1} & \textbf{Harmful Race} \\
  & GPT-OSS (6)~\cite{agarwal2025gptoss}               & LGO & 1.4K & 0&m10s & & DRF \\
  & SeerAttention (1)~\cite{gao2024seerattention}      & LSA & 0.1K & 0&m00s & & DRF \\
  & MInference (1)~\cite{jiang2024minference}          & LMI & 0.4K & 5&m23s & & DRF \\
  & Mamba-2 1.3B (2)~\cite{dao2024transformersssmsgeneralizedmodels} & LM2 & 0.2K & 0&m01s & & DRF \\
  & BitNet 1.58B (3)~\cite{bitnet}                     & LBN & 0.5K & 0&m00s & & DRF \\
  & RetNet (3)~\cite{retnet}                           & LRN & 0.2K & 0&m07s & & DRF \\
  & General-Purpose (45)                               & LGP & 5.2K & 1&m26s & 3 & Benign Races \\
\midrule
\multirow{9}{*}{\makecell[l]{TileOPs~\cite{tileops}\\(181 kernels)}}
  & DeepSeek V4 (5)      & TV4 & 0.9K & 0&m04s & \textbf{2} & \textbf{Harmful Races} \\
  & DeepSeek V3.2 (3)    & TV32 & 0.6K & 0&m13s & & DRF \\
  & DeepSeek NSA (4)     & TNS & 0.5K & 4&m59s & \textbf{2} & \textbf{Harmful Races} \\
  & DeepSeek V3 (1)      & TV3 & 0.7K & 12&m28s & & DRF \\
  & Qwen3.6 (4)          & TQ & 3.0K & 0&m10s & \textbf{1} & \textbf{Harmful Race}  \\
  & Mamba-2 1.3B (7)     & TM2 & 1.0K & 0&m00s &  & DRF \\
  & DeltaNet (3)~\cite{yang2024parallelizing} & TDN & 0.7K & 0&m06s & & DRF \\
  & GLA (3)~\cite{gla}   & TGL & 0.8K & 0&m01s & & DRF \\
  & General-Purpose (151) & TGP & 13.9K & 72&m43s & \textbf{1} & \textbf{Harmful Race} \\
\midrule
\makecell[l]{FlashQLA~\cite{flashqla2026}\\(9 kernels)}
  & Qwen3.6 (9)          & FQ & 2.6K & 15&m58s & \textbf{4} & \textbf{Harmful Races} \\
\midrule
\multirow{2}{*}{\makecell[l]{TileKernels~\cite{deepseekTileKernels}\\(48 kernels)}}
  & DeepSeek V4 (25)     & KV4 & 1.7K & 0&m17s & 1 & Benign Race \\
  & General-Purpose (23) & KGP & 2.3K & 0&m21s & 8 & Benign Races \\
\midrule
\multicolumn{3}{@{}l}{\textbf{Total (345 kernels)}} & \textbf{43.4K} & \textbf{157}&\textbf{m38s} & \textbf{12} & \textbf{Harmful Races} \\
\bottomrule
\end{tabular}
\vspace{-15pt}
\end{table}

\vspace{-5pt}
\subsection{Verifying Real-World GPU Kernels}
\label{section: benchmark verification}
We use \sys to verify 345 real-world GPU kernels from four open-source libraries: 107 from the \tilelang's kernel library~\cite{wang2026tilelang}, 181 from TileOPs~\cite{tileops}, 9 from Qwen FlashQLA~\cite{flashqla2026}, and 48 from DeepSeek TileKernels~\cite{deepseekTileKernels}. 

Table~\ref{tab:benchmarks} lists all 345 GPU kernels by library and model.
The 126 model-specific kernels implement core components of production models, such as Manifold Hyper-Connections in DeepSeek~V4~\cite{deepseekai2026deepseekv4} and Kimi Delta Attention in Kimi Linear~\cite{team2510kimi}.
Table~\ref{tab:benchmarks} also includes 219 general-purpose kernels that implement common operators every model builds on, such as General Matrix Multiplication, FlashAttention~\cite{dao2022flashattention}, and Mixture-of-Experts~(MoE)~\cite{shazeer2017}.
The Impl.~LoC column provides the lines of code~(LoC) in each kernel's source, 43.4K in total.
The Abbr. column provides abbreviations for each kernel, e.g., FQ-3 denotes FlashQLA's third kernel.

All kernels are written in \tilelang and compiled to TVM TIR for \sys to verify.  We verify each kernel on the NVIDIA Hopper~(\code{sm\_90})~\cite{nvidia_h100} and Blackwell~(\code{sm\_120})~\cite{nvidia_blackwell} architectures it targets.
This is because race freedom of the kernel compiled for one architecture does not imply race freedom for others.
We reuse the official, default kernel configurations in the upstream library, including model tensor shapes, software pipeline stages, etc.
\sys verifies each of them, with a total of 4,372 configurations in all 345 kernels.

Table~\ref{tab:benchmarks} reports \sys's per-model verification time and results for the Blackwell architecture. For each kernel, we report the largest verification time across its configurations.
All 345 kernels satisfy \sys's five well-formedness conditions, ensuring the verification results are sound.
The verification time ranges from under a second for BitNet~(LBN) to over an hour for the 151 general-purpose TileOPs kernels~(TGP).
As noted in Table~\ref{tab:benchmarks},
\sys finds 25 previously unknown data races: 12 harmful and 13 benign. 
The 12 harmful races span nine kernels and stem from five bugs.
\sys proves the remaining kernels to be data-race-free, denoted as DRF in Table~\ref{tab:benchmarks}.
Next, we discuss the races found.

\subsection{Finding Data Races and Bugs}
\label{section: bug finding}
As in Table~\ref{tab:benchmarks}, \sys uncovers 12 harmful races in verification.
Nine are \emph{compiler-introduced}: \tilelang miscompiled correct kernels. 
Three are \emph{developer-written}: the race was in the kernel source.
The 12 races are from five root causes:

\begin{figure}[t]
\lstset{linebackgroundcolor={%
    \ifnum\value{lstnumber}=\getrefnumber{line:kkt:cause} \color{causebg}\fi
    \ifnum\value{lstnumber}=\getrefnumber{line:kkt:w1} \color{posbg}\fi
    \ifnum\value{lstnumber}=\getrefnumber{line:kkt:w2} \color{posbg}\fi
    \ifnum\value{lstnumber}=\getrefnumber{line:kkt:r1} \color{posbg}\fi
    \ifnum\value{lstnumber}=\getrefnumber{line:kkt:r2} \color{posbg}\fi
    }
}
\begin{lstlisting}[style=tilelang]
__global__ void kkt_solve(...) {
  __shared__ float A_smem[16][16]; // A_i: diag block(*@\label{line:kkt:decl}@*)
  int tx = threadIdx.x;
  ...
  A_smem[..] = A_fragment[..];     // W1:A_smem[0..15](*@\label{line:kkt:w1}@*)
  if (tx/64 == 0) { // threads 0..63(*@\label{line:kkt:if-a}@*)
    for (ks=1; ks<16; ++ks) {
      ...(*@\label{line:kkt:sync1}@*)
      A_smem[ks] = A_sum;          // W2:A_smem[1..15](*@\label{line:kkt:w2}@*)
    }
  } else { // threads 64..127
    // missing barrier before R1/R2(*@\label{line:kkt:cause}@*)
    for (ks=1; ks<16; ++ks) {
      row = A_smem[ks];            // R1:A_smem[1..15](*@\label{line:kkt:r1}@*)
      for (kr=0; kr<ks; ++kr)    
       A_sum -= A_smem[kr]*row[kr];// R2:A_smem[0..14](*@\label{line:kkt:r2}@*)
  }} ...(*@\label{line:kkt:if-b}@*)
\end{lstlisting}
\vspace{-10pt}
\caption{Compiler-introduced races in FlashQLA library's \texttt{kkt\_solve} kernel, found by \sys. 
We reuse Figure~\ref{fig:buggy_666}'s colors to identify the races and root cause. The buffer names, compiler intrinsics, and address arithmetic are simplified.
}
\label{fig:buggy_kkt}
\vspace{-15pt}
\end{figure}

\para{Compiler Bug 1: Unsynchronized Warps}~The FlashQLA library's \texttt{kkt\_solve} kernel~\cite{flashqla2026} is correct at the source level, yet \tilelang~v0.1.7's \tilelang-to-TIR compilation introduces four cross-warp races on a shared-memory buffer.

Figure \ref{fig:buggy_kkt} shows the miscompiled kernel and explains how these four data races occurred and their root cause. 
The kernel implements the first stage of the Gated DeltaNet forward pass. It computes and inverts a matrix $A_i$ (\code{A\_smem[]}, line~\ref{line:kkt:decl}) that is stored in shared memory.
To invert $A_i$, \tilelang splits \texttt{kkt\_solve}'s $128$-thread consumer warpgroup into an if-branch (\code{tx/64==0}) and an else-branch, only the if-branch writing its rows back to the shared \code{A\_smem} buffer. 
Thus, the writes (\code{W1}, \code{W2})~(lines~\ref{line:kkt:w1},\ref{line:kkt:w2}) and the else-branch's reads (\code{R1}, \code{R2})~(lines~\ref{line:kkt:r1},\ref{line:kkt:r2}) access the same \code{A\_smem[1..14]} buffer from different warps.
No barrier orders the accesses from the two branches, causing four cross-warp races \code{\{W1,W2\}$\times$\{R1,R2\}}.

The four races share one root cause: the \tilelang compiler misrecognizes the whole if-else branch~(lines~\ref{line:kkt:if-a}--\ref{line:kkt:if-b}) as straight-line code that every thread runs from top to bottom.
In that view, \code{W2} and \code{R1,R2} belong to one thread and never conflict, and \code{W1} is already ordered before \code{R1,R2} by an inner-loop barrier~(line~\ref{line:kkt:sync1}); so \tilelang inserted no barrier.

\para{Compiler Bug 2: Untracked Blackwell Write Instruction} Five kernels across the \tilelang and TileOPs libraries are correct at source, yet \tilelang~v0.1.12's \tilelang-to-TIR compilation introduces a shared-memory race in each.

We show the representative race inside the Kimi Delta Attention kernel \code{chunk\_intra\_token\_parallel} from the \tilelang library.
The remaining kernels share the same root cause.
The kernel's \tilelang-level source is race-free:
\begin{lstlisting}[style=tilelang]
... = Q_i_shared[..]    // Read Q_i_shared
T.clear(Sum_Aqk_shared) // Write 0 to Sum_Aqk_shared
\end{lstlisting}
It first reads one logical buffer~(\code{Q\_i\_shared}) from shared memory, then zeroes another~(\code{Sum\_Aqk\_shared}). The two operations access distinct logical buffers and thus can never race.
The race is introduced in translating \tilelang source to TVM TIR. The \tilelang compiler first observes that the two logical buffers' lifetimes are disjoint, so it allocates them to the same shared-memory address \code{buf\_dyn\_shmem}: 
\begin{lstlisting}[style=tilelang]
Q_i_shared = buf_dyn_shmem+0     // aliased buffer
Sum_Aqk_shared = buf_dyn_shmem+0 // same address
\end{lstlisting}
Next, on Blackwell, \tilelang compiles the \code{T.clear} into a synchronous bulk-store intrinsic \code{ptx\_st\_bulk\_shared}, which zeroes the whole 1024-byte buffer in one instruction.
However, the compiler fails to track \code{ptx\_st\_bulk\_shared} as a write, so it never orders it against the aliased buffer's reads, causing a cross-thread read--write race in the translated TIR:
{
\lstset{linebackgroundcolor={%
    \ifnum\value{lstnumber}=2  \color{posbg}\fi
    \ifnum\value{lstnumber}=4 \color{posbg}\fi
    }
}
\begin{lstlisting}[style=tilelang]
tx = threadIdx.x
... = Q_i_shared[tx*4 : tx*4+4] // Read
if tx == 0: // lowered T.clear
  ptx_st_bulk_shared(Sum_Aqk_shared,1024,0) // Write
\end{lstlisting}}
\para{Developer-Written Bugs}The remaining three harmful races are from kernels' source code, all in the TileOPs library: two DeepSeek~V4 components and one general-purpose kernel. 

First, \code{EngramGateConvBwdKernel} in TileOPs' DeepSeek~V4 module has an inter-block read-write race on global memory:
{
\lstset{linebackgroundcolor={%
    \ifnum\value{lstnumber}=\getrefnumber{line:engram:read} \color{posbg}\fi
    \ifnum\value{lstnumber}=\getrefnumber{line:engram:write} \color{posbg}\fi
    }
}
\begin{lstlisting}[style=tilelang]
bid = blockIdx.x
for p in range(4):
  d_vnorm += (...) * dvhat_buf[bid+3-p] // Read(*@\label{line:engram:read}@*)
dvhat_buf[bid] = ...  // Write(*@\label{line:engram:write}@*)
\end{lstlisting}}
Here block \code{bid} reads \code{dvhat\_buf[bid+1]}~(line~\ref{line:engram:read}, \code{p=2}), while block \code{bid+1} writes the same address~(line~\ref{line:engram:write}).
Nothing synchronizes the two blocks, so whenever the write happens first, block \code{bid} reads the incorrect, overwritten value of \code{dvhat\_buf}.

Second, \code{MHCPostKernel} in TileOPs' DeepSeek~V4 module has an intra-block write--write race on shared memory: 
{
\lstset{linebackgroundcolor={%
    \ifnum\value{lstnumber}=\getrefnumber{line:mhc:write} \color{posbg}\fi
    }
}
\begin{lstlisting}[style=tilelang]
for i,j in T.Parallel(4,64): // 1 thread per (i,j)
  x_out_shared[i*4+j] = h_post[i]*(...) // Write(*@\label{line:mhc:write}@*)
\end{lstlisting}}
Here, the write index (line~\ref{line:mhc:write}) uses an incorrect stride of 4 instead of the correct row width of 64. So threads \code{(i=0,j=8)} and \code{(i=2,j=0)} concurrently write to \code{x\_out\_shared[8]}, with different values \code{h\_post[0]} versus \code{h\_post[2]}.

Third, \code{BatchNormFwdTrainKernel} in TileOPs introduces an intra-block read--write race on global memory:
{
\lstset{linebackgroundcolor={%
    \ifnum\value{lstnumber}=\getrefnumber{line:bn:rmw} \color{posbg}\fi
    }
}
\begin{lstlisting}[style=tilelang]
bx = blockIdx.x
mean[bx] = 0.9*mean[bx]+...// read-then-write(*@\label{line:bn:rmw}@*)
\end{lstlisting}}
All threads within the block read and write \code{mean[bx]} concurrently~(line~\ref{line:bn:rmw}), and the kernel is expected to update \code{mean[bx]} exactly once. 
So whenever a thread finishes its write, a later thread will read the updated \code{mean[bx]}, thereby incorrectly updating \code{mean[bx]} twice and silently corrupting the result.

\para{Security Implications of Harmful Races}
The 12 harmful races silently corrupt model training and inference.
In training, two DeepSeek~V4 backward kernels in \tilelang and TileOPs compute incorrect gradients.
In inference, six forward kernels of Qwen~3.6, Kimi Linear, and DeepSeek models produce incorrect outputs.
Moreover, the race in TileOPs' \code{BatchNormFwdTrainKernel} corrupts the running mean during training, and propagates the corrupted value into inference.
All bugs are confirmed by developers and fixed upstream.

\para{Benign Races}
Besides the 12 harmful races, 
\sys reports 13 same-value write races in the \tilelang, TileOPs and TileKernels libraries~(Table~\ref{tab:benchmarks}).
These same-value write races will not corrupt computation results.

\newcommand*\rot[1]{\rotatebox{45}{\makebox[0pt][l]{#1}}}
\begin{table}[t]
\centering
\caption{Harmful race detection on real-world GPU kernels.
}
\label{tab:reproductions}
\scriptsize
\vspace{-5pt}
\renewcommand{\code}[1]{\textcolor{mycodegray!90}{\scalebox{0.78}{\texttt{#1}}}}
\setlength{\tabcolsep}{1.5pt}
\setlength{\aboverulesep}{0.4ex}
\setlength{\belowrulesep}{0.4ex}
\begin{tabular}{@{}llccccc@{}}
\toprule
\textbf{Library} & \textbf{Kernel / Issue}
& \rotatebox{62}{\textbf{\sys}}
& \rotatebox{62}{\textbf{\tilelang}}
& \rotatebox{62}{\textbf{FaialAA}}
& \rotatebox{62}{\textbf{GPUVerify}}
& \rotatebox{62}{\textbf{\textsc{Weft}}} \\
\midrule
\multicolumn{7}{c}{\textit{Compiler-introduced races}} \\
\cmidrule{1-7}
\tilelang & \code{chunk\_intra\_token\_parallel}$^\dagger$ & \cmark & \xmark & -- & -- & -- \\
 & \code{mhc\_bwd}$^\dagger$ & \cmark & \xmark & -- & -- & -- \\
 & Issue \#96~\cite{tilelang96} & \cmark & \xmark & -- & -- & -- \\
 & Issue \#666~\cite{tilelang666} & \cmark & \xmark & -- & -- & -- \\
 & Issue \#1257~\cite{tilelang1257} & \cmark & \xmark & \cmark & \cmark & -- \\
 & Issue \#1822~\cite{tilelang1822} & \cmark & \xmark & -- & -- & -- \\
\cmidrule{1-7}
TileOPs & \code{nsa\_mean\_pooling}$^\dagger$ & \cmark & \xmark & -- & -- & -- \\
 & \code{nsa\_cmp}$^\dagger$ & \cmark & \xmark & -- & -- & -- \\
 & \code{gdn\_prefill}$^\dagger$ & \cmark & \xmark & -- & -- & -- \\
\cmidrule{1-7}
 FlashQLA & \code{kkt\_solve}$^\dagger$ & \cmark & \xmark & -- & -- & -- \\
\cmidrule{1-7}
TVM & Issue \#10210~\cite{tvm10210} & \cmark & -- & \cmark & \cmark & -- \\
 & Issue \#17439~\cite{tvm17439} & \cmark & -- & \cmark & \cmark & -- \\
\midrule
\multicolumn{7}{c}{\textit{Developer-introduced races}} \\
\cmidrule{1-7}
TileOPs & \code{EngramGateConvBwdKernel}$^\dagger$ & \cmark & \xmark & -- & -- & -- \\
 & \code{MHCPostKernel}$^\dagger$ & \cmark & \cmark & -- & -- & -- \\
 & \code{BatchNormFwdTrainKernel}$^\dagger$ & \cmark & \xmark & -- & -- & -- \\
\cmidrule{1-7}
OpenMM & \code{computeRange}~\cite{openmm65caf22} & \cmark & -- & \cmark & \cmark & -- \\
 & \code{reduceValue}~\cite{openmmde666e3} & \cmark & -- & \cmark & \xmark & -- \\
 & \code{computeBucketPositions}~\cite{openmm9abaa58} & \cmark & -- & \cmark & \cmark & -- \\
\cmidrule{1-7}
Megatron-LM & \code{cuComputeGradInput}~\cite{megatron5478d6} & \cmark & -- & \cmark &\ ~\xmark$^{*}$ & -- \\
 & \code{cuApplyLayerNorm}~\cite{megatron1ec6b0} & \cmark & -- & \cmark &\ ~\xmark$^{*}$ & -- \\
\cmidrule{1-7}
CUDA SDK & \code{reduceMultiPass}~\cite{harris2007optimizing} & \cmark & -- & \cmark & \cmark & -- \\
\bottomrule
\end{tabular}

{\scriptsize
\vspace{2pt}
\setlength{\tabcolsep}{2pt}
\begin{tabular}{@{}p{0.42\linewidth}@{}p{0.58\linewidth}@{}}
\cmark: Race detected & \texttt{--}:~~Unsupported operations or parse failure\\
\xmark: Race missed   & \xmark$^{*}$: Unsound, claims the buggy kernel race-free\\
$^\dagger$: New bugs found by \sys & \\
\end{tabular}
}
\vspace{-10pt}
\end{table}

\subsection{Comparison with State-of-the-Art Verifiers}
\label{section: sota comparison}
\vspace{-2pt}
To compare \sys with prior race freedom verifiers, we evaluate them on 24 confirmed, real-world harmful races~(Table~\ref{tab:reproductions}), including the 12 newly found by \sys~(\S\ref{section: bug finding}) and 12 previously reported ones. 
The bugs span both classical kernels synchronized by single-stage \code{\_\_syncthreads}, and modern GPU kernels with asynchronous operations.

\para{Real-World Race Suite}
Table~\ref{tab:reproductions} classifies races by root cause.
The compiler-introduced races come from the \tilelang~\cite{wang2026tilelang} and TVM~\cite{tvm} compilers; the developer-written races are from TileOPs~\cite{tileops}, OpenMM~\cite{openmm}, CUDA~SDK~\cite{harris2007optimizing}, and Megatron-LM~\cite{shoeybi2019megatron}.
We verify the compiled kernels directly on their generated TVM TIRs, and port hand-written CUDA kernels to semantics-preserving TVM TIRs.

\para{Result}\sys detects all 24 harmful races and proves each upstream-fixed kernel race-free. In comparison, none of the four prior verifiers captures all races.
The first race checker is \tilelang's \code{verify\_parallel\_loop} pass~\cite{wang2026tilelang}. 
It checks only source-level races inside \code{T.Parallel} loop bodies and runs before barrier insertion and other \tilelang-to-CUDA passes.
So it misses all \tilelang-introduced races.
Among the three \tilelang-source, developer-introduced races, it captures only the \code{MHCPostKernel}'s race.
FaialAA~\cite{faialaa} and GPUVerify~\cite{GPUVerify} take each kernel's CUDA source as input. They model single-stage \code{\_\_syncthreads} and atomics but no asynchronous operations, 
so both fail on every kernel that uses mbarriers or asynchronous copies. 
GPUVerify is moreover \emph{unsound}, claiming the 2 Megatron-LM harmful races to be race-free.
Lastly, \textsc{Weft}~\cite{weft}  takes each kernel's PTX as input. 
It models Kepler-era named barriers~\cite{nvidia_kepler}, but lacks support for modern PTX instructions these kernels require. 

The root difference between \sys and these verifiers is that \sys orders asynchronous operations by estimating their runtime barrier phases~(\S\ref{section:semantics}--\ref{section: loop inv}).
In contrast, these verifiers either model synchronous barriers only~\cite{faialaa,GPUVerify}, whose phases are determined by the program structure alone; or compute the concrete phases of every node~\cite{weft}, failing to scale to real-world GPU kernels with large or non-constant loop bounds.

\subsection{Manual Verification Efforts}
\label{section: manual efforts} 
\sys's manual effort consists of a one-time, offline effort to mechanize soundness proofs in Rocq, and an optional, per-kernel effort to declare functional constraints in source.

\vspace{3pt}
\noindent \textbf{Soundness Proofs} are mechanized in Rocq~\cite{the_rocq_development_team_2025_17473943} with 11.9K lines of code.
Table~\ref{tab:coq} breaks the proof into four parts.

\begin{table}[t]
\centering
\caption{Line-of-code breakdown of soundness proofs.}
\label{tab:coq}
\vspace{-5pt}
\scriptsize
\setlength{\tabcolsep}{9pt}
\begin{tabular}{@{}llr@{}}
\toprule
\textbf{Type} & \textbf{Component} & \textbf{Rocq LoC} \\
\midrule
Definition & GPU kernel syntax and semantics & 0.6K \\
           & Well-formedness conditions~(\S\ref{section: conditions}) & 1.2K \\
\midrule
Proof & Syntactic-to-semantic condition refinement & 7.8K \\
      & Soundness of \sys's axioms~(Theorems~\ref{thm:barrier}--\ref{thm:no-interleaving}) & 2.3K \\
\midrule
\multicolumn{2}{@{}l}{\textbf{Total}} & \textbf{11.9K} \\
\bottomrule
\end{tabular}
\end{table}

\begin{table}[t]
\centering
\caption{Line-of-code breakdown of functional constraints.}
\label{tab:manual}
\vspace{-5pt}
\scriptsize
\setlength{\tabcolsep}{6pt}
\begin{tabular}{@{}llrr@{}}
\toprule
\textbf{Type} & \textbf{Constraint Form} & \textbf{\#Kernels}  & \textbf{Total LoC} \\
\midrule
Injectivity  & \lstinline[style=hbplain]|forall t1!=t2, map(t1) != map(t2)|   &11 & 145 \\
Consistency & \lstinline[style=hbplain]|forall p,t, pad(p) => (p != row(t))| & 2 & 7  \\
Monotonicity & \lstinline[style=hbplain]|forall i, seqlen[i] < seqlen[i+1]|   & 3 &  43 \\
\midrule
\textbf{Total} & & \textbf{16} & \textbf{195} \\
\bottomrule
\end{tabular}
\vspace{-10pt}
\end{table}

First, we define the GPU kernel syntax and semantics, covering the operations in Table~\ref{tab:ops}.
The semantics define how a kernel executes: each thread runs its operations in program order, threads are interleaved in arbitrary order, and each asynchronous copy completes at any time after its issue. 
They model asynchronous operations following the NVIDIA PTX specification~\cite{nvidia_ptx_isa}.
Second, we define each well-formedness condition in two forms: a syntactic form over the kernel's \emph{program structure}, and a semantic form over its \emph{executions}.
The syntactic form is used by the well-formedness checker~(Figure~\ref{fig:impl}), and the semantic form is used in the soundness proofs.
Third, we prove that every syntactically well-formed kernel is always semantically well-formed.  This syntactic-to-semantic refinement takes most of the proof.
Lastly, we prove that Theorems~\ref{thm:barrier}--\ref{thm:no-interleaving} hold for all semantically well-formed kernels~(\S\ref{section: soundness}).
Therefore, once \sys accepts a kernel (i.e., the kernel is syntactically well-formed), every happens-before edge derived from its axioms holds in every execution.

\begin{figure*}[t]
  \centering
  \includegraphics[width=\textwidth]{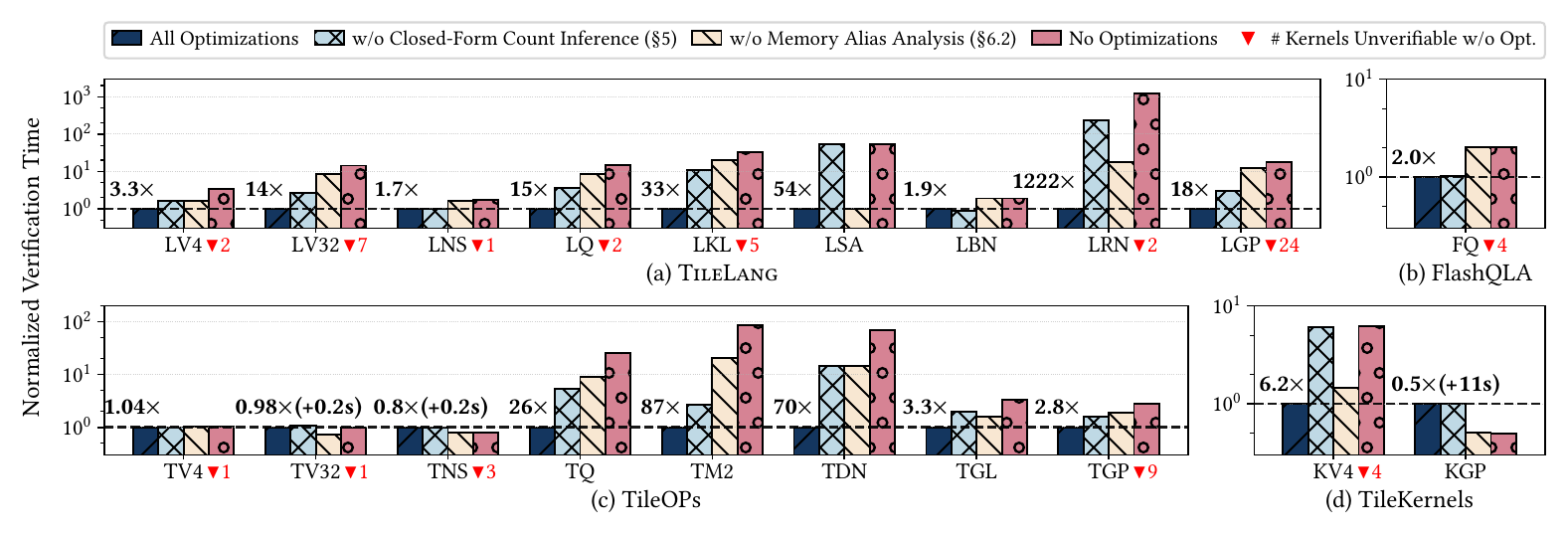}
\vspace{-25pt}
  \caption{End-to-end verification time of kernels targeting NVIDIA Blackwell, normalized to all-optimizations baseline ($=1.0$).
  }
  \label{fig:selective ablation}
  \vspace{-10pt}
\end{figure*}

\vspace{3pt}
\noindent \textbf{Functional constraints} fall into three recurring forms (Table~\ref{tab:manual}).
First, \textbf{Injectivity} was discussed in \S\ref{section: functional constraints} and requires an input tensor to map distinct indices to distinct values; it occurs in 11 attention, MoE routing, and KV-cache kernels.

Second, \textbf{Consistency} requires two input tensors to describe the same mapping.  
For example, the same kernel in \S\ref{section: functional constraints} writes \code{slot} in two ways. 
Each block \code{bx} writes zero to its self-indexed \code{slot[bx]}~(lines~\ref{line:moe:if1}--\ref{line:moe:w1}), and writes its own \code{token[bx]} to \code{slot[i]}, the slot mapped by \code{t2p}~(lines~\ref{line:moe:if2}--\ref{line:moe:w2}):
{\lstset{linebackgroundcolor={\ifnum\value{lstnumber}=\getrefnumber{line:moe:w1} \color{posbg}\fi\ifnum\value{lstnumber}=\getrefnumber{line:moe:w2} \color{posbg}\fi}}
\begin{lstlisting}[style=tilelang]
bx = blockIdx.x; i = t2p[bx];
if (expert[bx] < 0) // slot[bx] not owned by expert(*@\label{line:moe:if1}@*)
  slot[bx] = 0;     // W1(*@\label{line:moe:w1}@*)
if (t2p[bx] >= 0)  (*@\label{line:moe:if2}@*)
  slot[i] = token[bx]; // W2(*@\label{line:moe:w2}@*)
\end{lstlisting}}
An inter-block write--write race can happen when block \code{2} has \code{expert[2]<0} and clears \code{slot[2]}~(lines~\ref{line:moe:if1}--\ref{line:moe:w1}); and another block \code{3} is mapped to the same slot by \code{i=t2p[3]=2}, thus also writes \code{slot[2]}~(line~\ref{line:moe:w2}).
Such \code{t2p} and \code{expert} are shown below:

{
\centering
\includegraphics[width=\linewidth]{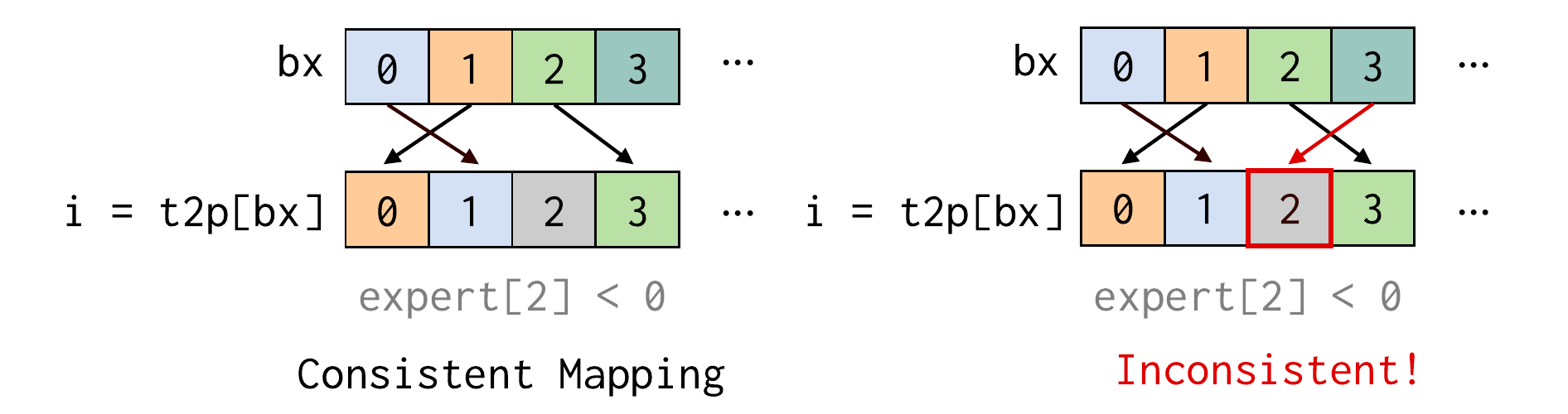}
}
In practice, the race never happens because the host-side code 
marks \code{slot[2]} as not owned (\code{expert[2]<0}) only when \code{t2p} maps no block to it. 
In \sys, declaring this consistency between \code{expert} and \code{t2p} removes the spurious race:
\vspace{-2pt}
\begin{lstlisting}[style=coq,xleftmargin=1em,xrightmargin=0em]
T.assert(forall bx bx', expert[bx] < 0 => (t2p[bx'] != bx))
\end{lstlisting}
\vspace{-2pt}
Third, \textbf{Monotonicity} requires a strictly increasing tensor:
\vspace{-3pt}
\begin{lstlisting}[style=coq,xleftmargin=1em,xrightmargin=0em]
T.assert(forall i, seqlen[i] < seqlen[i+1])
\end{lstlisting}
\vspace{-2pt}
In practice, developers define each functional constraint based on knowledge from the race report and host-side source code.
When \sys reports a race, it provides the concrete input values that trigger the race.
Developers then review the host-side code to understand whether such input values can ever be produced at launch time, and declare correct constraints.
An incorrect declaration will be rejected at kernel launch and thus cannot violate the soundness.
We defined all constraints for the 16 kernels in a few days.


\subsection{Verification Performance}
\label{section: runtime}
Table~\ref{tab:benchmarks} reports the end-to-end data-race freedom verification time with all optimizations enabled, including closed-form count inference~(\S\ref{section: loop inv}), and alias analysis~(\S\ref{section: address reasoning}).
The total time is within three hours across the 345 GPU kernels.

Figure~\ref{fig:selective ablation} quantifies the contribution of optimizations by disabling them individually and in combination, under the same kernel configurations as Table~\ref{tab:benchmarks}.
Each bar reports one kernel group's total time, normalized to its time with all optimizations enabled, and the x-axis labels each group by its abbreviation.
The factor over each group is the speedup of all optimizations over none.
Disabling closed-form count inference forces \sys to verify kernels with all synchronizing loops unrolled, leaving 78 unverifiable kernels with symbolic or large bounds; their proofs cannot terminate within a one-day timeout.
We exclude them from every bar and mark their per-group number in red. 
Five groups~(LV3,~LGO,~LMI,~LM2,~TV3) have no kernel remaining so they are omitted in Figure~\ref{fig:selective ablation}.

Overall, enabling all optimizations achieves a total $20\times$ speedup.
First, closed-form count inference enables verification over the 78 kernels above and speeds up $5.1\times$ on the remaining 267.
Second, alias analysis speeds up $1.6\times$ over all 345 kernels, reducing 87 minutes and 78\% of full race queries~(23,794 total).
It performs best on software-pipelined kernels, whose happens-before order is expensive to reason about, up to seconds per pair. 
It adds seconds to the total cost when happens-before reasoning is cheap to solve in milliseconds, as reported at TV32, TNS, and KGP groups~(Figure~\ref{fig:selective ablation}).

%% file: sections/related.tex
\vspace{-15pt}
\section{Related Work}
\vspace{-5pt}
\para{Static GPU Race Verification}GPUVerify~\cite{GPUVerify} verifies CUDA and OpenCL kernels in Hoare Logic with Boogie~\cite{barnett2005boogie}.
PUG~\cite{pug} encodes CUDA kernels into SMT, but unsoundly misses cross-iteration races~\cite{cogumbreiro2021checking}, while ESBMC-GPU~\cite{esbmcgpu} applies context-bounded model checking.
FaialAA~\cite{faialaa} checks race freedom via behavioral memory-access protocols to eliminate false positives.
\textsc{Volta}~\cite{volta} checks ML kernel equivalence and race freedom by symbolic evaluation, and M2K~\cite{m2k} extracts host-side shape constraints to symbolically execute CUDA kernels.
All six model synchronous barriers only.
\textsc{Weft}~\cite{weft} verifies kernels with Kepler-era \emph{named barriers}, and SentryWard~\cite{sentryward} checks warp-specialized PTX kernels, but both unroll loops to compute concrete barrier phases on fixed inputs.
TxVerify~\cite{txverify} proves compiled PTX kernels interactively in Lean with manual per-kernel proofs and hardware axioms~\cite{txverifytcld}.
In contrast, \sys automatically verifies modern GPU kernels across general inputs by estimating barrier phases with static occurrence counts.

Another line prevents races by defining domain-specific languages~(DSLs). Accelerate~\cite{Accelerate}, Futhark~\cite{futhark}, and \textsc{Lift}~\cite{lift} use functional data-parallel languages to reject conflicting memory accesses, while Descend~\cite{descend} and Exo-GPU~\cite{exogpu} enforce safe memory and Tensor Core scheduling via ownership and effect types.
Cypress~\cite{Cypress} and tile-level DSLs such as \tilelang~\cite{wang2026tilelang} and cuTile~\cite{cutile} delegate synchronization to the DSL compiler, which can cause races per se. In contrast, \sys verifies compiled TVM TIR, capturing races caused by both compilers and developers.

\para{Dynamic GPU Race Detection} Another line of work detects kernel races by monitoring execution. NVIDIA Compute Sanitizer~\cite{computesanitizer} is the de facto standard.
Research tools such as CURD~\cite{curd},~ScoRD~\cite{scord},~iGUARD~\cite{iguard},~HiRace~\cite{hirace}, SuperCollider~\cite{supercollider}, and CuFuzz~\cite{cufuzz2026} cover more memory spaces and synchronization scopes.
These detectors can find real races but cannot prove data-race freedom:  a race is reported only when the tested input and interleaving trigger it.
In contrast, \sys soundly verifies data-race freedom over all legitimate kernel inputs and thread interleavings~(\S\ref{section: soundness}).

\para{Ordering by Counting} 
Vector clocks decide happens-before by comparing per-thread event counts~\cite{fidge1987timestamps, fasttrack}.
The Bulk Synchronous Parallel model orders computation by superstep number~\cite{valiant1990}.
X10 clocks~\cite{charles2005x10} and phasers~\cite{shirako2008phasers} order each signal before the waits of later phases.
All the counts above are runtime state.
Static analyses of barrier programs count at compile time~\cite{aiken1998barrier, zhang2007barrier}, but target synchronous barriers only.
In contrast, \sys is the first to order modern GPU kernels' asynchronous operations by static occurrence counts~(\S\ref{section: wf conditions}).

%% file: sections/conclusion.tex
\vspace{-5pt}
\section{Limitations and Future Work}
\label{section: limitation}
\vspace{-5pt}
\para{Limitations}
\sys only accepts and verifies well-formed kernels under Table~\ref{tab:ops}'s operations.
For operations, Table~\ref{tab:ops} does not include cross-block synchronizations~\cite{cuda-guide, nvidia_h100}~(\S\ref{section: overview}).
So \emph{deterministic backward kernels}~\cite{flashattention3, zadouri2026flashattention} and \emph{mega-kernels}~\cite{cheng2026mpk} that rely on cross-block orderings are out of \sys's scope.
For well-formedness conditions, they can be violated when the kernel's control-flow depends on runtime values.
So \emph{persistent kernels} using software-~\cite{flashattention3, ye2025flashinfer} or hardware-based~\cite{nvidia_blackwell} dynamic schedulers are out of \sys's scope. 
\sys is sound but not complete. It can report spurious races because of missing functional constraints or SMT solver timeouts.

\para{Future Work}
\sys's applicability can be broadened by porting it to other kernel languages~\cite{Thakkar_CUTLASS_2023,triton,cutile}.
Manual efforts can be reduced by inferring functional constraints from host code~\cite{nayak2026towards, m2k}.
Extending \sys to verify functional correctness and other properties is future work.

%% file: sections/proof.tex
\section{The Soundness Proof}
\label{app:proofs}

\noindent\textbf{Theorem 1.} \emph{For a well-formed GPU kernel, every happens-before edge derived by the barrier synchronization axiom~(\S\ref{section:semantics}) holds in every execution.}

\vspace{5pt}
\noindent\emph{Proof Sketch.} Consider a node $n_1$ of \code{b.arrive} and a node $n_2$ of \code{b.wait}.
Let $\phi_a$ be the phase $n_1$'s arrival contributes to and $\phi_w$ the phase $n_2$'s wait observes.
Barrier \code{b}'s phase increases with time~(\S\ref{section:semantics}), and phase $\phi_a$ completes at phase $\phi_a + 1$, so $n_1$ happens-before $n_2$ when $\phi_a < \phi_w$.
Write $c_a = \cnt_a(n_1)$ and $c_w = \cnt_w(n_2)$ for their occurrence counts.
The barrier synchronization axiom derives the edge when $c_a + \delta_b \le c_w$, so soundness reduces to proving:
\begin{smalleq}
\[
c_a + \delta_b \le c_w \implies \phi_a < \phi_w
\]
\end{smalleq}To achieve this, we introduce two lemmas to bound the real hardware phases $\phi_a/\phi_w$ by the static occurrence counts $c_a/c_w$ under the well-formedness conditions:
\begin{smalleq}
\[
\phi_a \le c_a - 1 \ \ (\textsc{Lemma 1}); \ \ \  \phi_w \ge c_w - \delta_b \ \  (\textsc{Lemma 2})
\]
\end{smalleq}Applying them with the preconditions yields the ordering:
\begin{smalleq}
\begin{align*}
c_a + \delta_b \le c_w
&\implies (\phi_a + 1) + \delta_b \le c_w && \text{(by \textsc{Lemma 1})}\\
&\implies \phi_a < \phi_w && \text{(by \textsc{Lemma 2})}
\tag*{\qed}
\end{align*}
\end{smalleq}We state and prove the two phase-bound lemmas below and mechanize them in Rocq.

\begin{lemma}[Arrival Phase Bound]
\label{lem:arrive-bound}
When barrier \code{b} receives an \code{arrive}, \code{b}'s phase is less than the \code{arrive}'s occurrence count, i.e., $\phi_a \le c_a - 1$.
\end{lemma}
\noindent\emph{Proof Sketch.}
By the phase definition~(\S\ref{section:semantics}), when a thread executes a \code{b.arrive}, barrier \code{b}'s phase is
\begin{smalleq}
\[
\phi_a \le \lfloor N/E\rfloor
\]
\end{smalleq}where $E$ is \code{b}'s expected arrival count and $N$ the number of prior arrivals it has received; so it suffices to show $N < c_a \cdot E$.

Let $c_a^{(t)}$ be the number of prior arrivals \code{b} has received from each participating thread $t$ just before $n_1$; the arriving thread's own prior count is $c_a - 1$ by definition~(\S\ref{section:semantics}).
We prove that when the kernel satisfies \textsc{Exact-Arrival-Count} and \textsc{Exact-Participation}, these counts differ by at most one across threads:
\begin{smalleq}
\[
\forall t, t',\ \ c_a^{(t)} \le c_a^{(t')}+1
\]
\end{smalleq}The arriving thread's own prior count is $c_a - 1$, so for any other thread $t$, we have $c_a^{(t)} \le c_a$.
By \textsc{Exact-Participation}, every arrival that \code{b} receives is issued by one participating thread, so $N = \sum_t c_a^{(t)}$.
Summing over the $E$ participating threads:
\begin{smalleq}
\[
N = \sum_t c_a^{(t)} \le c_a(E-1) + (c_a - 1) < c_a \cdot E
\]
\end{smalleq}Hence we prove $\phi_a \le c_a - 1$.\hfill$\qed$

\begin{lemma}[Wait Phase Bound]
\label{lem:wait-bound}
When a thread's \code{b.wait} on barrier \code{b} returns, \code{b}'s phase is at least the \code{wait}'s occurrence count minus the initial parity $\delta_b$~(\S\ref{section:semantics}), i.e., $\phi_w \ge c_w - \delta_b$.
\end{lemma}
\noindent\emph{Proof Sketch.}
A \code{wait} returns once the barrier's parity differs from the value it requested, and the parity flips each time the barrier completes a phase.
Let $p_j$ be the phase at which the thread's $j$-th \code{wait} on \code{b} returns.
By \textsc{Parity-Correctness}, each successive \code{wait} requests the opposite parity, which is exactly the parity left when the previous one returned; so it blocks at least until the next flip:
\begin{smalleq}
\[
p_j \ge p_{j-1} + 1
\]
\end{smalleq}For the base case, the first \code{wait} requests parity $\delta_b$: it blocks for the first flip if $\delta_b = 0$, returning no earlier than phase $1$; and returns at once if $\delta_b = 1$, no earlier than phase $0$. Either way $p_1 \ge 1 - \delta_b$, and induction yields $p_j \ge j - \delta_b$.
The returning \code{wait} is its thread's $c_w$-th on \code{b} by definition~(\S\ref{section:semantics}), so
\begin{smalleq}
\begin{equation*}
\phi_w = p_{c_w} \ge c_w - \delta_b \tag*{\qed}
\end{equation*}
\end{smalleq}

\noindent\textbf{Theorem 2.} \emph{For a well-formed GPU kernel, every happens-before edge derived by the two asynchronous completion axioms~(\S\ref{section:semantics}) holds in every execution.}

\vspace{5pt}
\noindent\emph{Proof Sketch.}
The two axioms follow the two completion mechanisms~(\S\ref{section:semantics}): mbarrier-based and async-group~\cite{nvidia_ptx_isa}.
For the mbarrier-based axiom, consider a node $n_1$ of \code{TMA\_LOAD} on mbarrier \code{b} and a node $n_2$ of \code{b.wait}.
Let $\phi_{tma}$ be the \emph{last-byte phase} at which $n_1$'s last byte arrives, and $\phi_w$ the phase $n_2$'s wait observes.
Phases complete in order~(\S\ref{section:semantics}), so $n_1$ happens-before $n_2$ when $\phi_{tma} < \phi_w$.
Write $c_{tma} = \cnt_{tma}(n_1)$ and $c_w = \cnt_w(n_2)$.
The axiom derives the edge when $c_{tma} + \delta_b \le c_w$, so soundness reduces to proving:
\begin{smalleq}
\[
c_{tma} + \delta_b \le c_w \implies \phi_{tma} < \phi_w
\]
\end{smalleq}The \code{wait} side is Lemma~\ref{lem:wait-bound}, unchanged; for the \code{TMA\_LOAD} side, Lemma~\ref{lem:tma-bound} below bounds the last-byte phase:
\begin{smalleq}
\[
\phi_{tma} \le c_{tma} - 1 \ \ (\textsc{Lemma 3}); \ \ \  \phi_w \ge c_w - \delta_b \ \  (\textsc{Lemma 2})
\]
\end{smalleq}The two bounds combine as in Theorem~\ref{thm:barrier}.

For the async-group axiom, the asynchronous operation and the \code{wait\_group} execute in the same thread.
When more than $N$ \code{commit\_group}s lie between them, the operation belongs to a group older than the newest $N$.
A \code{wait\_group(N)} returns only after all but its newest $N$ groups complete~\cite{nvidia_ptx_isa}, so the operation has completed before the \code{wait\_group} returns.\hfill$\qed$

\begin{lemma}[Last-Byte Phase Bound]
\label{lem:tma-bound}
When a \code{TMA\_LOAD}'s last byte arrives at barrier \code{b}, \code{b}'s phase is less than the \code{TMA\_LOAD}'s weighted occurrence count, i.e., $\phi_{tma} \le c_{tma} - 1$.
\end{lemma}
\noindent\emph{Proof Sketch.}
By the phase definition~(\S\ref{section:semantics}), \code{b} advances a phase only once the bytes it receives meet the declared $\mathsf{expect\_tx(b)}$; so just before the last byte arrives,
\begin{smalleq}
\[
\phi_{tma} \le \lfloor B/\mathsf{expect\_tx(b)}\rfloor
\]
\end{smalleq}where $B$ is the number of prior bytes \code{b} has received.
By \textsc{Exact-Copy-Bytes} and \textsc{Exact-Participation}, the first $c_{tma}$ phases issue at most $c_{tma} \cdot \mathsf{expect\_tx(b)}$ bytes in total before gating~(\S\ref{section: conditions}).
Since this \code{TMA\_LOAD}'s last byte has not yet arrived, $B < c_{tma} \cdot \mathsf{expect\_tx(b)}$, so $\phi_{tma} \le c_{tma} - 1$.\hfill$\qed$

\vspace{5pt}
\noindent\textbf{Theorem 3.} \emph{For a kernel satisfying \textsc{Write-Independence}, every node's occurrence count is interleaving-independent.}

\vspace{5pt}
\noindent\emph{Proof Sketch.}
A node's occurrence count is the number of same-kind nodes its thread has issued through it~(\S\ref{section:semantics}), so it is determined by the thread's sequence of issued operations.
Thread interleaving affects this sequence only through memory: reordering other threads changes only the values the thread reads from kernel-written locations.
By \textsc{Write-Independence}, no branch condition, loop bound, or synchronization argument depends on the kernel's writes.
We prove by induction over the thread's execution that under any two memories agreeing on the kernel's inputs, the thread takes the same control path and issues the same operation sequence.
Hence, every node's occurrence count is the same in every interleaving.\hfill$\qed$